# Pressure Reconstruction in Pipe Fittings by Separating the Mean and Transferring Spatial Profiles

Y. Zhang[1], F. Ou[1], D. Xiang[1†], X. Zheng[1], M. Mao[1], Z. Zhou[2] and Z. Chen[2]

*[1] School of Artificial Intelligence, Guangzhou Maritime University, Guangzhou 510725, China*
*[2] School of International Exchange, Guangzhou Maritime University, Guangzhou 510725, China*
*†Corresponding Author Email: danxiang@gzmtu.edu.cn*

**ABSTRACT**

A pipe-fitting surrogate can predict the operating pressure accurately and still misplace the pressure drop across a restriction. Pointwise losses give the large differences between operating levels more influence than small spatial changes. Even with separate loss weights, an additive decoder can shift a constant between its global and local outputs. We develop a reconstruction that predicts the pressure level from geometry and operating conditions and centers the spatial field over the requested points. We prove that resampling the queries preserves the predicted mean and derive a bound on errors in regional pressure differences. We also determine the lowest error attainable by nonnegative rescaling of a fixed pattern. To transfer pressure patterns between related fittings, we align samples along the inlet–outlet chord and combine scaled profiles from nearby geometries. On 30 withheld valves, the split decoder reduced the spatial root mean square error of interior pressure from 49.65 to 45.79 kPa relative to an additive decoder with identical loss weights and pressure constraints. Among 12 models of comparable size, the split decoder gave the lowest spatial error, 4.9% below FLARE++. FLARE gave the lowest full-field error. In a separate retrospective test withholding two fitting families together, profile transfer reduced spatial error relative to a uniform field from 13.48 to 11.57 kPa on 93 bends and from 68.54 to 58.84 kPa on 65 conical outlets.

## 1. INTRODUCTION

A valve designer needs both the operating pressure and the location of the pressure drop. A uniform field can capture most of the pressure variation between cases yet miss the drop across a restriction. The distinction matters when water and gas share a fitting but differ greatly in pressure scale.

Classical correlations relate pipe losses to geometry and flow regime (Dean, 1927; Itō, 1959; Moody, 1944). Surrogates for computational fluid dynamics (CFD) also resolve spatial variation (Brunton et al., 2020; Duraisamy et al., 2019). Recent studies predict pressure and velocity inside a regulating valve (Liu et al., 2025) and vary flow conditions in a curved duct (Tsgoev et al., 2026). Transfer to a new fitting family raises a further question. How much of the predicted pressure variation occurs in the right places?

Neural operators use learned bases or spectral interactions (Azizzadenesheli et al., 2024; Kovachki et al., 2023; Li et al., 2021; Lu et al., 2021). Graphs (Li et al., 2020; Pfaff et al., 2021), deformation maps and latent grids (Li, Huang, et al., 2023; Li, Kovachki, et al., 2023) accommodate irregular geometries. PGD-NO uses mesh connectivity and dihedral angles to form tokens (Zhong et al., 2026). Our archive provides point samples without connectivity, which favor set encoders and point attention (Qi, Su, et al., 2017; Qi, Yi, et al., 2017; Zaheer et al., 2017; Zhao et al., 2021).

Attention can route information through a small set of latent states (Alkin et al., 2024; Jaegle et al., 2021; Vaswani et al., 2017). Transolver groups points into learned slices (Wu et al., 2024). Transolver++ adapts the assignment temperature to each point (Luo et al., 2025), while Transolver-3 partitions the computation for large meshes (Zhou et al., 2026). FLARE pools features through learned queries (Puri, Joglekar, et al., 2026). In the FLARE++ preprint, the queries also depend on the input (Puri, Bandreddi, et al., 2026). These mechanisms control how points interact. A separate question is whether changing the query set changes the predicted pressure level.

We develop a pressure decoder that separates the operating level from spatial variations in pipe fittings. Its two branches exchange information between near-wall and interior points, following the anchored-branched universal physics transformer (AB-UPT) (Alkin et al., 2025). We combine learned slices (Wu et al., 2024) with gated experts inspired by the general neural operator transformer (GNOT) (Hao et al., 2023).

Pressure recovery (Sousa et al., 2024) and flow reconstruction (Kojima et al., 2026; Olapojoye et al., 2026) can draw on physical constraints (Karniadakis et al., 2021; Li et al., 2024; Raissi et al., 2019) and task weighting (Chen et al., 2018; Kendall et al., 2018). Yet a constant can move freely between the global and point outputs of an additive decoder, even when the loss assigns different weights to the mean and the fluctuations. We use the orthogonality of the pressure mean and the deviations to connect reconstruction with transfer. Specifically, we (1) predict the level from geometry and operating conditions and prove that centering the point output makes the reconstructed mean independent of query sampling, (2) derive a sharp error bound for regional pressure differences and a projection guarantee for reference fields within the fluid-specific bounds, and (3) establish the minimum error under nonnegative rescaling of a fixed pattern and transfer the pattern between related fittings by aligning samples in inlet-to-outlet order.

## 2. PRESSURE REPRESENTATION

We consider steady fields in a pipe fitting with prescribed operating conditions. Geometry comes from valid fluid points in a saved simulation. Let $d_i$ denote wall distance at position $x_i$ and $\hat{g}_i$ the estimated unit gradient of that distance into the fluid. The projected position and outward normal are

$$x_{s,i} = x_i - d_i \hat{g}_i, n_{s,i} = -\hat{g}_i. \tag{1}$$

We assign pressure sampled in the adjacent fluid to the projected position. We refer to this quantity as near-wall pressure. Interior queries retain their fluid coordinates. The predictor uses normalized positions, available normals, length scales and operating conditions. Both training and evaluation use point clouds extracted from simulation geometries.

For either domain, let $p_i$ be the static pressure at sample $i$ among $N$ points in one case. The target pressure level and deviation are

$$\mu = N^{-1} \sum_{i=1}^{N} p_i, r_i = p_i - \mu. \tag{2}$$

Every sample carries equal weight. This average depends on the sampling distribution and may differ from a volume or area average. For a nonempty query set $Q$ of size $n$, an overbar with subscript $Q$ denotes its arithmetic mean. Training uses subsets of the available points. Evaluation of a complete sampled field uses all $N$ points.

In the unconstrained sum $g + u_i$, replacing the outputs by $g + t$ and $u_i - t$ leaves every pressure unchanged. Requiring the spatial contribution to have zero sample mean fixes the scalar contribution for each field.

## 3. METHOD AND ANALYSIS

### 3.1 Separating pressure level and spatial variation

Figure 1 shows the split reconstruction (Split). We add the condition embedding $c$ to geometry and query tokens and to the pooled geometry before the two scalar heads. Each head predicts a pressure level parameter $a$ from geometry and conditions alone. Near-wall and interior queries attend to the geometry tokens and exchange information before separate decoders produce point outputs $b_i$.

The point path first assigns points to learned slices, averages their features within each slice and distributes the result of attention between slices back to the points. It then mixes expert outputs with position-dependent weights. We center the result after the final pointwise layer so that an output bias cannot shift the pressure level.

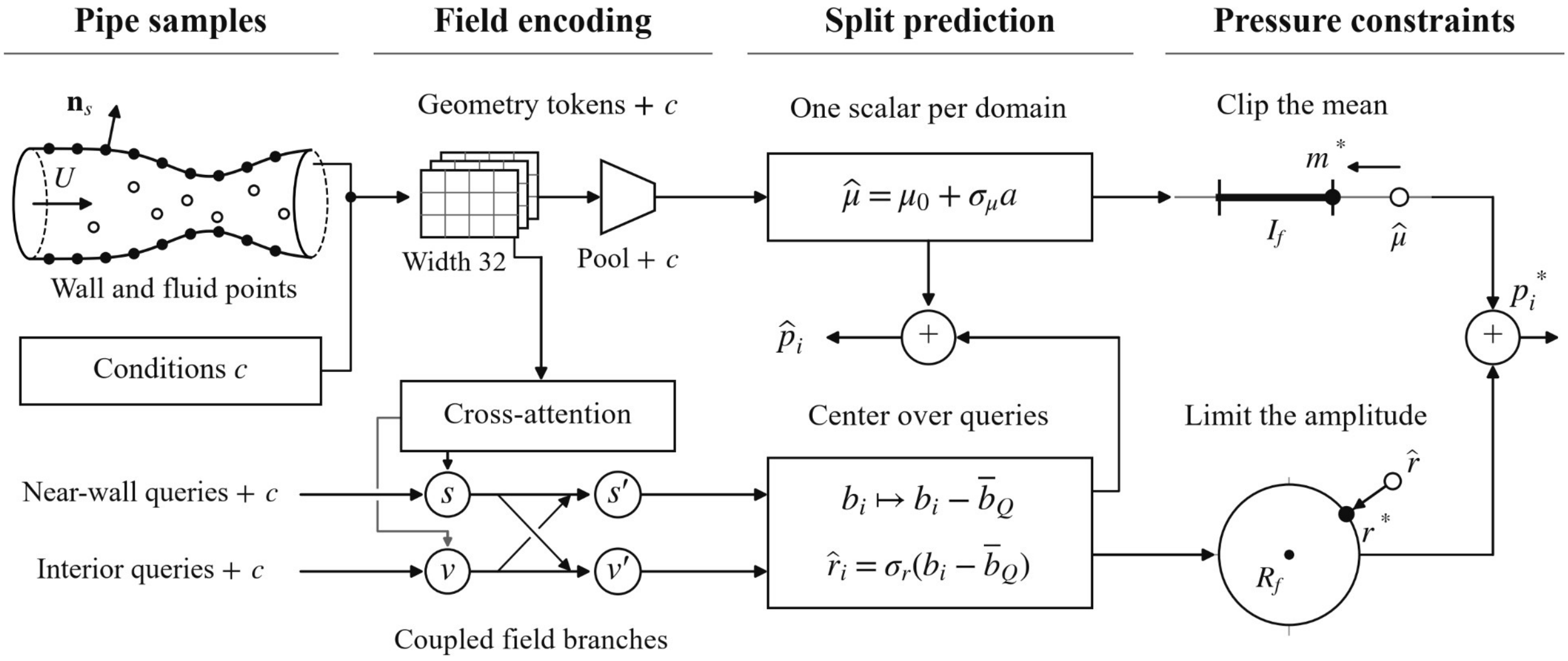

**Fig. 1 Pressure reconstruction for near-wall and interior queries. Filled and open circles on the fitting indicate wall and fluid samples. The two branches exchange information before centering. The right panel shows the optional constraints on the mean and amplitude.**

Let $\mu_0$ and $\sigma_\mu$ be the mean and standard deviation of the training case means. Let $\sigma_r$ be the pooled root mean square of training deviations. The scales are positive and specific to each domain. We reconstruct pressure by

$$\hat{\mu} = \mu_0 + \sigma_\mu a, \hat{r}_i = \sigma_r (b_i - \bar{b}_Q), \tag{3}$$

$$\hat{p}_i = \hat{\mu} + \hat{r}_i. \tag{4}$$

**Proposition 1.** For any fixed reconstructed field on $Q$, the representation as a constant plus a zero-mean vector is unique. Its mean in Eq. (4) is unchanged by resampling the queries with fixed geometry and conditions.

**Proof.** If $\hat{p}_i = m + v_i$ and $\sum_{i \in Q} v_i = 0$, averaging yields $m = \bar{\hat{p}}_Q$. Subtraction determines $v_i$. Equation (3) gives a zero-mean vector for every draw, and $a$ depends only on the fixed inputs. The uniqueness applies to the reconstructed components. Adding a constant to every $b_i$ leaves the centered output unchanged.

The level target uses all labels in the case. The local target uses the current query mean so that the spatial residuals sum to zero on the training subset. Define

$$z_\mu = \frac{\hat{\mu} - \mu}{\sigma_\mu}, z_i = \frac{\hat{r}_i - p_i + \bar{p}_Q}{\sigma_r}. \tag{5}$$

The pressure loss and its derivatives are

$$L_p = \frac{z_\mu^2}{2} + \frac{1}{2n} \sum_{i \in Q} z_i^2, \tag{6}$$

$$\frac{\partial L_p}{\partial a} = z_\mu, \frac{\partial L_p}{\partial b_i} = \frac{z_i}{n}, \sum_i \frac{\partial L_p}{\partial b_i} = 0. \tag{7}$$

Indeed, differentiating the centering operation subtracts the mean of the $z_i$, which vanishes. For an additive decoder in physical units, the same level loss contributes $(g + \bar{u}_Q - \mu)/(n \sigma_\mu^2)$ to each local derivative. Equation (7) removes this term at the outputs. The two paths still update shared encoder weights.

Let $M_Q$ be the predicted mean over a random query set and let $\delta_Q = M_Q - \mu$. Write $B$ for the expectation of this error over draws and $V$ for its variance. Since the deviation from $B$ has zero expectation,

$$E_Q[\delta_Q^2] = B^2 + V. \tag{8}$$

With fixed $g$, an additive decoder has $V = Var_Q(\bar{u}_Q)$. For Split, Proposition 1 gives $V = 0$ at deterministic inference with fixed geometry. The remaining mean squared error is the squared bias.

Write $e_i = \hat{p}_i - p_i$ and let $E$ denote the root mean square error (RMSE) after centering each complete field. Expanding the squared differences gives

$$E^2 = \frac{1}{N} \sum_i (e_i - \bar{e})^2 = \frac{1}{2N^2} \sum_{i,j} (e_i - e_j)^2. \tag{9}$$

This identity evaluates the mean squared error of all ordered pressure differences in linear time. Each pair receives equal weight, and the mean squared difference error equals $2E^2$.

Let $s$ and $\hat{s}$ be the root mean square amplitudes of the two centered fields and $\rho$ their correlation when both amplitudes are positive. A uniform field has spatial error $s$. Expanding Eq. (9) gives

$$E^2 - s^2 = \hat{s}(\hat{s} - 2\rho s). \tag{10}$$

The prediction improves on a uniform field precisely when $0 < \hat{s} < 2\rho s$. For a fixed nonconstant pattern, completing the square gives an optimum at $s\,max(\rho, 0)$ and a minimum error of $s\sqrt{1 - max(\rho, 0)^2}$. This diagnostic uses the reference field. A constant prediction gives $E = s$.

Equation (10) also separates pattern fidelity from amplitude calibration. For two predictions with the same positive amplitude $t$, subtracting their squared errors gives $E_1^2 - E_2^2 = 2ts(\rho_2 - \rho_1)$. Under this condition, a lower spatial error measures a closer alignment with the reference pattern.

### 3.2 Pressure constraints and regional contrasts

A dynamic pressure scale motivates a dependence on the square of the prescribed inlet speed $U$. We allow the training data for each fluid $f$ to determine the coefficients. With reference pressure $p_0$, let $l_f$ and $h_f$ be the minimum and maximum of $(\mu - p_0)/U^2$ over the training cases of that fluid. Let $c_f$ be the maximum of $s/U^2$. We require positive speeds. For a new case set

$$I_f = p_0 + U^2[l_f, h_f], R_f = c_f U^2. \tag{11}$$

Each fluid has its own limits for the near-wall and interior fields. We estimate each limit from the corresponding training samples using the same pressure and speed units at inference.

For fields $u$ and $v$ define the squared sample distance $J(u, v) = N^{-1} \sum_i (u_i - v_i)^2$. The admissible fields have mean in $I_f$ and centered root mean square at most $R_f$. Projected Split uses the closest field in this set,

$$m^* = clip(\hat{\mu}, I_f), r^* = \alpha \hat{r}, \tag{12}$$

$$\alpha = min(1, R_f/\hat{s}), p^* = m^* + r^*. \tag{13}$$

For zero predicted amplitude set $\alpha = 1$. The same operation applies to a direct predictor by first centering its output.

**Proposition 2.** If the reference field lies in the admissible set, the decrease in mean squared error is at least the squared norm of the correction,

$$J(\hat{p}, p) - J(p^*, p) \geq J(\hat{p}, p^*). \tag{14}$$

**Proof.** Constant and centered vectors are orthogonal in the sample inner product. Minimizing squared distance therefore separates into scalar projection onto an interval and radial projection onto a centered ball. These are Eqs. (12) and (13). The set is closed and convex. Along the segment from $p^*$ to any feasible $p$, the one-sided derivative of squared distance from $\hat{p}$ is nonnegative at $p^*$. Hence the inner product of $\hat{p} - p^*$ and $p^* - p$ is nonnegative. Expanding the square proves Eq. (14), an application of the convex projection principle (Boyd & Vandenberghe, 2004).

For an active radial constraint, the exact spatial gain follows by applying Eq. (10) at amplitudes $\hat{s}$ and $R_f$. With $E^*$ denoting corrected spatial error,

$$E^2 - (E^*)^2 = (\hat{s} - R_f)(\hat{s} + R_f - 2\rho s). \tag{15}$$

When $s \leq R_f$, the gain is at least $(\hat{s} - R_f)^2$, even if the mean falls outside its interval. For $s = 0$ the cross term vanishes.

Let $A$ and $B'$ be disjoint, nonempty sets of queries with counts $n_A$ and $n_B$. Write $D$ for the mean pressure on $A$ minus the mean on $B'$. Define $K$ by $K^2 = N(1/n_A + 1/n_B)$. The sharp error bound is

$$|\hat{D} - D| \leq K E. \tag{16}$$

To see this, assign each point in $A$ weight $1/n_A$, each in $B'$ weight $-1/n_B$ and all others zero. These weights sum to zero, so their dot product with the error equals their dot product with the centered error. The two Euclidean norms are $K/\sqrt{N}$ and $\sqrt{N}E$. Cauchy–Schwarz gives Eq. (16), with equality when the centered error is proportional to the weights.

A narrow region increases $K$. Projection multiplies each contrast by $\alpha$ because the pressure level cancels. Positive multipliers preserve its sign.

### 3.3 Transfer of pressure profiles between fittings

Rescaling preserves the spatial pattern. We therefore construct an independent estimator that uses the port frames to retrieve training profiles on a fixed cloud (Fig. 2). Its neighbors depend on this cloud. The query invariance in Proposition 1 applies to the neural estimator.

Let $e$ be the unit vector from the inlet center to the outlet center. We sort points by $(x_i - x_{in}) \cdot e$, retain file order for ties and partition the ranks into $M$ equal bins. Rank measures a sample fraction along the chord, independent of streamline length.

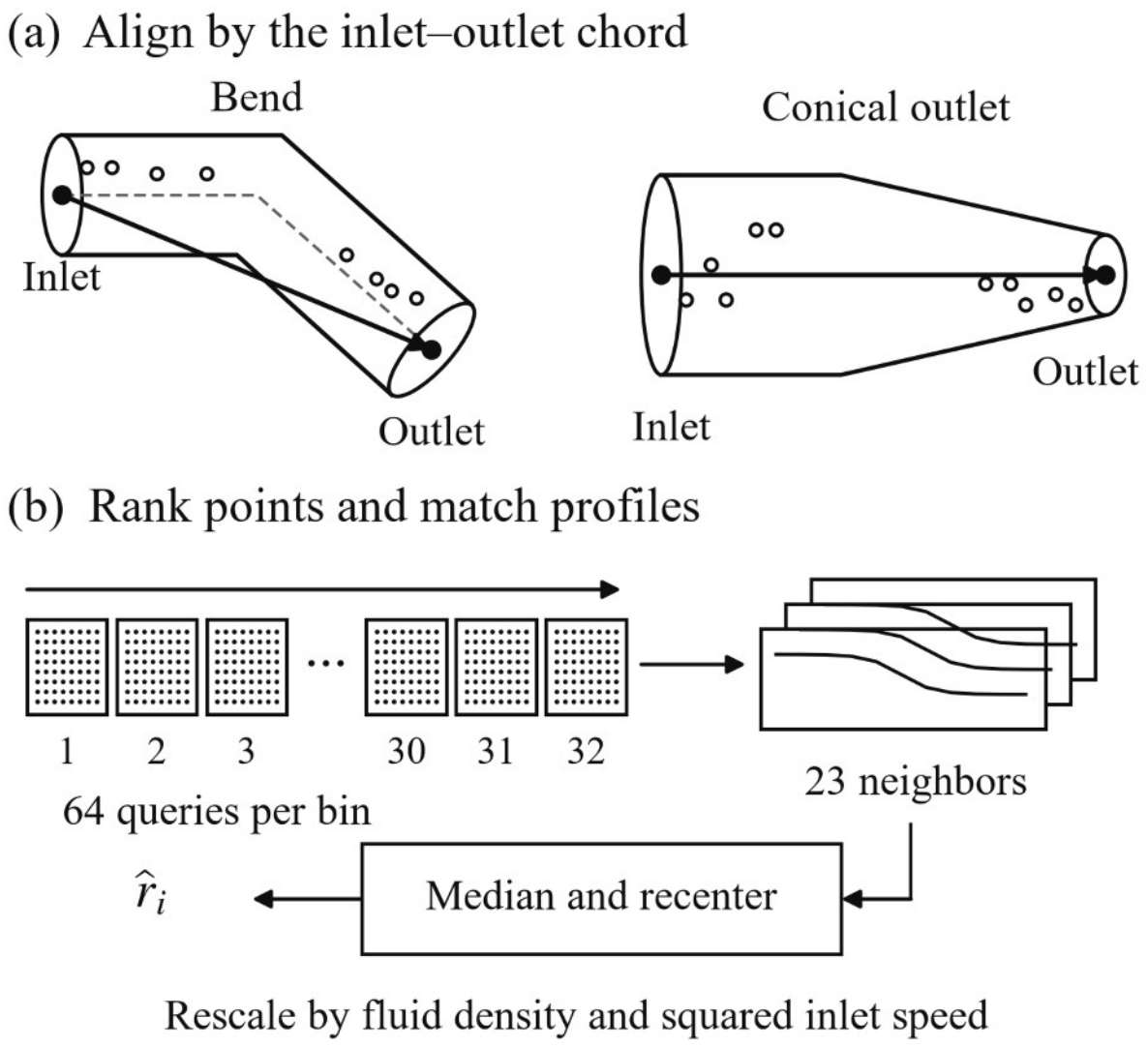

**Fig. 2 Profile transfer between fittings. The solid arrow joins the two port centers. The dashed line follows the bend. Equal counts give each bin the same weight in the pressure mean.**

To characterize each end, we project its sample patch onto the plane normal to the local port axis. We define the end spread as the square root of the product of the two largest eigenvalues of the projected covariance, computed with the patch count as divisor. We denote the two spreads by $A_{in}$ and $A_{out}$. Both have units of area. Our two matching coordinates are the negative dot product of the two inward unit port axes and $\log(A_{out}/A_{in})$. We select the closest training cases by Euclidean distance in these coordinates, using training order to break ties. Rigid motion preserves dot products and covariance eigenvalues, leaving both ranks and matching coordinates unchanged.

For fluid $f$, let $\rho_f$ be the median of its training case densities. For each neighbor we compute the mean of $(p_i - p_0)/(\rho_f U^2)$ and the bin averages of its deviations from that mean. We take the median of the means and, separately, the median at each bin. Subtracting the average of the bin medians restores zero mean. We multiply both components by the target $\rho_f U^2$, add $p_0$ to the level and assign each query the sum for its bin.

Let $\bar{r}_j$ be the reference deviation averaged over bin $j$, $\hat{r}_j$ the assigned deviation and $W$ the mean squared variation within bins. The residuals about each bin average sum to zero, so

$$E^2 = W + \frac{1}{M}\sum_{j=1}^{M}(\hat{r}_j - \bar{r}_j)^2. \tag{17}$$

Thus $\sqrt{W}$ is the spatial RMSE floor for this partition. We can also exchange the two estimators' means and deviations to isolate their contributions to full error.

# 4. EXPERIMENTS AND DISCUSSION

## 4.1 Simulation archive and training protocol

The first batch comprised 635 SOLIDWORKS Flow Simulation cases from 15 fitting families. We extracted 632 point clouds and retained 631 cases with the required field labels. We excluded 127 of 365 second-batch cases. Overlapping flags covered 86 near-stagnant flows, 34 with goal completion below 99.9% and 20 with peak speeds above 500 m/s.

Table 1 partitions the 869 cases. First-batch evaluation shares families and studies with training. In batch two, six families supply training cases and the orifices supply validation cases. We withhold all planar-disk throttling valves. Studies V1 to V4 contain 6, 9, 6 and 9 valves, respectively.

**Table 1 Cases after screening. The two evaluation groups are scored separately.**

| Batch | Fit | Validation | Held out | Total |
| --- | --- | --- | --- | --- |
| First | 527 | 52 | 52 | 631 |
| Second | 202 | 6 | 30 | 238 |
| Both | 729 | 58 | 82 | 869 |

We sample fluid positions within each computational box. Each case has 1,024 geometry points, 1,024 near-wall queries at those same locations and 2,048 interior queries. Weighted least squares on up to 32 fluid neighbors estimates the wall-distance gradient in Eq. (1), with a local covariance direction as fallback. For the valves, the median across cases of the median distance from a source sample to the wall was 0.812 mm.

The solver exports describe steady flow with compressibility, gravity and heat transfer disabled. The median ratio of sampled to solver pressure range was 0.731 for the first evaluation group and 0.693 for valves. Peak speed ratios were 0.960 and 0.951. All predictors are scored against CFD at the same sampled locations.

The extraction interface reported 1,420 to 5,897,892 mesh cells in the first batch and 94,136 to 202,740 in the second. Each second-batch count includes fluid and solid cells. The valves had 62,321 to 66,746 fluid cells. Our errors quantify agreement with the archived simulation. Turbulence closure affects near-wall estimates (Menter, 1994), and a grid convergence assessment would require a refinement series at fixed conditions (Celik et al., 2008; Roache, 1994; Stern et al., 2001).

The operating vector comprises 281 values, their availability flags, 19 categorical entries and four logarithmic length scales. We retain 42 entries with training standard deviation at least $10^{-8}$ and standardize them on that partition. Family and study labels are excluded. We use the default fluid recorded in the solver, which agrees with the archived densities when a study title differs.

Seven first-batch evaluation cases matched a standardized training vector exactly. Five shared both the raw settings and the bounding box with a training case. No valve, withheld bend or withheld conical outlet shared this combination with its training set. All 869 ordered geometry point arrays were distinct. Each valve had at least one port frame entry outside the training range.

The 20 targets comprise six near-wall and 14 interior quantities. Alongside static pressure we supervise shear, friction and boundary-layer thickness near the wall, and velocity, total and dynamic pressure, density, temperature, turbulence quantities and wall distance in the interior. We mask missing labels. All pressure and velocity queries are labeled. Speed is the norm of velocity.

The network uses width 32, two heads and 12 geometry sites with six neighbors each. Shared self-attention and cross-attention precede one decoder block per domain, with 12 near-wall and 24 interior anchors. The residual modules use 16 slices per head and three coordinate-gated experts of hidden width 64, with zero-initialized output projections.

Direct adds the two outputs and penalizes pointwise error. Loss only applies Eq. (6) to the mean and deviations of the same sum. Split uses Eqs. (3) and (4) with identical targets and loss scales to Loss only. We also refit Split with either or both residual modules removed.

The comparators include a width-152 multilayer perceptron (MLP), a width-129 PointNet with max pooling and a width-90 DeepONet with 45 basis functions per domain. A width-76 graph network uses two residual updates on six-neighbor geometry graphs and a displacement-gated transfer to queries. Only the MLP omits the geometry cloud.

Transolver and Transolver++ use three blocks, four heads and 16 slices per head at widths 80 and 88. Transolver++ learns a temperature per point and head. We sample Gumbel noise only during training to make evaluation deterministic. FLARE and FLARE++ use three four-head blocks with 24 latent queries per head at widths 80 and 72. FLARE++ adds a gated correction to the queries. GNOT uses four width-20 blocks with two heads and two banks of three experts. All five use domain tags, pipe-specific input and output maps and the Direct objective. The three recent adaptations differ from Split by at most 1.34% in parameter count.

All 15 configurations use seeds 42, 43 and 44 and 24 epochs, each with one visit per case in batches of up to 48. Within each seed we match case order and draws of 48 geometry, 24 near-wall and 48 interior points without replacement. Shared pipe layers start identically. AdamW uses cosine decay from 0.002 to zero, weight decay $10^{-4}$ and gradient clipping at unit norm.

Every six epochs we evaluate validation fields, retaining the lowest standardized mean squared error across 20 channels. Of 36 matched fits in Table 2, 19 selected the last epoch. Evaluation uses 768 geometry points and all queries together.

Timings include output conversion over 246 calls per model after warm-up. The three new models were timed in a later session. In the original 27 matched fits, pressure contributed 0.34% to 0.63% of the validation objective at selection. Ranking by pressure alone changed seven of nine ranks. We retained the joint criterion throughout.

This retrospective study began with 21 fits, followed by 15 further fits and finally nine for Transolver++, FLARE and FLARE++. Each training partition defines its own scales and constraints.

**Table 2 Parameters and selected epochs for seeds 42, 43 and 44. Times are median CPU milliseconds per case on four threads.**

| Model | Parameters | Epochs | ms/case |
| --- | --- | --- | --- |
| MLP | 127,244 | 6/12/6 | 7.44 |
| PointNet | 127,601 | 6/6/6 | 7.80 |
| DeepONet | 128,360 | 12/6/6 | 4.83 |
| Local graph | 127,024 | 24/24/24 | 56.79 |
| Transolver | 125,840 | 24/24/24 | 46.15 |
| GNOT | 130,072 | 24/12/18 | 82.82 |
| Transolver++ | 128,439 | 24/24/24 | 20.33 |
| FLARE | 126,980 | 12/12/24 | 16.96 |
| FLARE++ | 125,672 | 12/24/6 | 27.33 |
| Direct | 127,378 | 12/24/24 | 52.19 |
| Loss only | 127,378 | 12/24/24 | 41.34 |
| Split | 127,378 | 24/24/24 | 54.20 |

## 4.2 Pressure reconstruction and matched comparisons

Level, Local and Full denote RMSE of the sample mean, centered field and complete field. Equal sample counts give cases equal weight in pooled mean square. We report the average of three seed-level RMSEs. We average errors over seeds before comparing individual cases. The supplement gives seed variability.

With geometry fixed, we drew 16 sets of 24 near-wall and 48 interior queries per case and seed (Fig. 3). For Loss only, the median standard deviation of the predicted interior mean was 4.64 kPa on the first batch and 4.53 kPa on valves. The maximum for Split over 246 case and seed combinations was 0.000029 kPa, consistent with Eq. (8) up to rounding.

Relative to Loss only, Split reduced interior level RMSE by 28.09 kPa on valves (Table 3) and increased it by 30.41 kPa in the first batch. Query invariance removes sampling variance but leaves the bias to be learned.

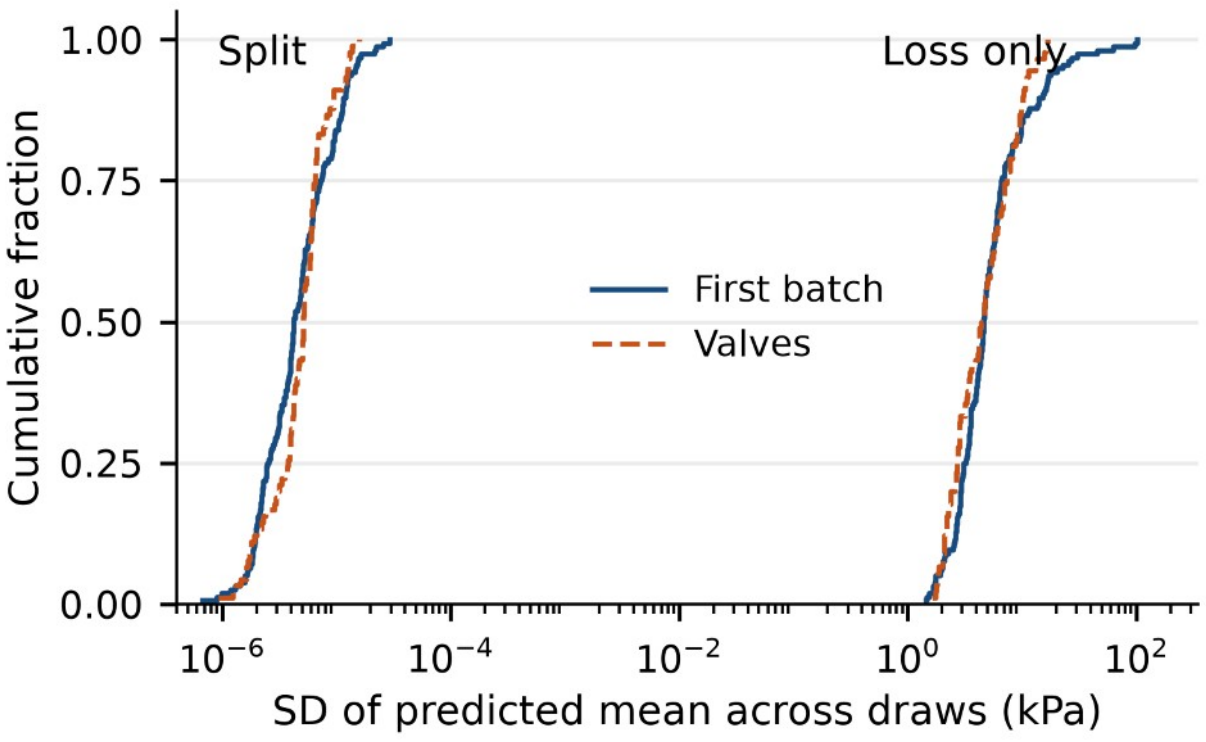

**Fig. 3 Variation of the predicted mean over 16 query draws for each case and seed. The horizontal scale is logarithmic.**

**Table 3 Valve pressure RMSE (kPa) by domain and reconstruction. Each row averages three seeds.**

| Domain | Model | Level | Local | Full |
| --- | --- | --- | --- | --- |
| Wall | Direct | 141.40 | 71.84 | 158.72 |
| | Loss only | 149.89 | 66.97 | 164.27 |
| | Split | 129.39 | 65.40 | 145.15 |
| Interior | Direct | 157.88 | 55.83 | 167.69 |
| | Loss only | 181.66 | 51.59 | 188.98 |
| | Split | 153.57 | 46.91 | 160.78 |

To isolate the reconstruction, we paired Loss only and Split by case and seed. Spatial RMSE on the valves fell from 51.59 to 46.91 kPa. Split had a lower three-seed mean error on all 30 valves and a lower error at every seed on 10 of them. On the first batch it improved 31 of 52 cases but gave a higher pooled RMSE (Table 4).

Figure 4 compares spatial correlations with the CFD fields. After averaging correlations over seeds within each case, the median rose from 0.199 to 0.588 for water and from 0.025 to 0.289 for methane. Split increased correlation in 89 of the 90 paired predictions. The diagnostic minimum RMSE under optimal nonnegative rescaling fell from 46.29 to 39.30 kPa.

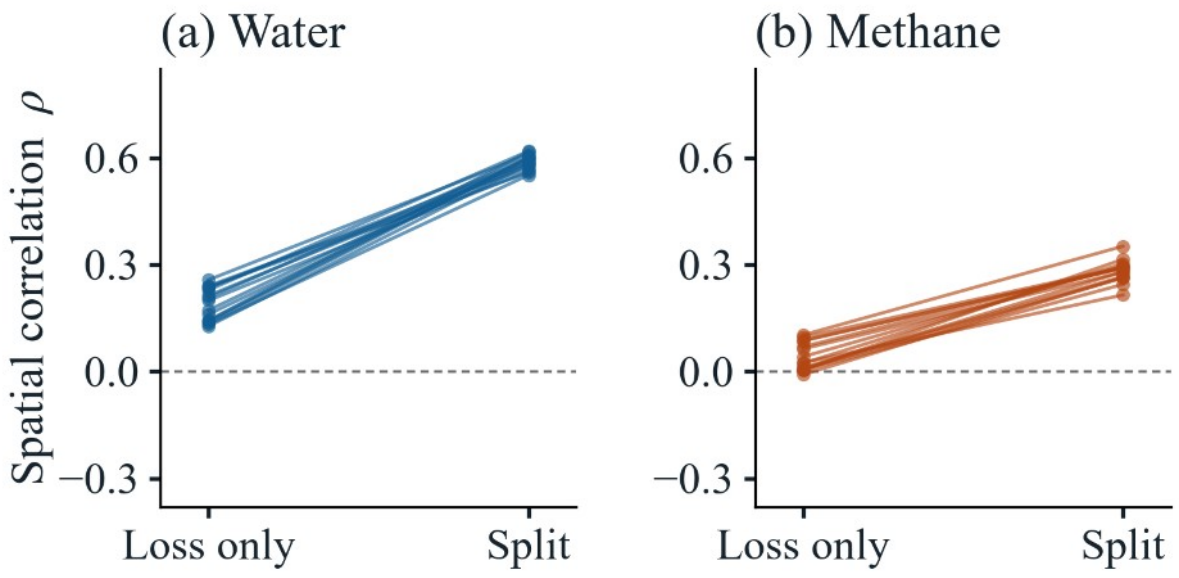

**Fig. 4 Spatial correlation with CFD for the loss-matched decoders. Each line connects the seed means for one valve case. Each fluid has 15 cases.**

Variation between case means accounts for 94.88% of training interior pressure variance. The constant predictor uses the training mean of 239.18 kPa. Its spatial error equals that of every uniform field, even one supplied with the exact case mean.

Split gave the lowest spatial RMSE on valves among the 12 matched networks (Table 4). FLARE++ came closest to Split at 48.16 versus 46.91 kPa. Transolver++ reduced the spatial error of Transolver from 60.53 to 52.12 kPa. Compared with FLARE++, Split had lower pooled error at all three seeds and lower mean error on six individual valves. These six had the largest pressure variations.

GNOT and FLARE gave the lowest full valve errors, 140.82 and 141.05 kPa. Relative to GNOT, the 19.96 kPa higher full error of Split comprised 17.73 kPa from squared group bias, 4.06 kPa from variation in level error and −1.83 kPa from spatial error. We divided each mean square difference by the sum of the full RMSEs within seed before averaging.

**Table 4 Interior pressure RMSE (kPa) before projection. A denotes the first batch and V denotes valves.**

| Model | A local | A full | V local | V full |
|---|---|---|---|---|
| Constant | 100.26 | 483.69 | 48.58 | 163.21 |
| MLP | 93.84 | 407.90 | 51.68 | 173.13 |
| PointNet | 93.42 | 371.27 | 50.67 | 190.54 |
| DeepONet | 94.24 | 371.32 | 57.91 | 177.00 |
| Local graph | 162.81 | 228.84 | 67.55 | 175.58 |
| Transolver | 111.58 | 184.19 | 60.53 | 199.89 |
| GNOT | 107.88 | 205.30 | 52.46 | 140.82 |
| Transolver++ | 103.94 | 237.53 | 52.12 | 193.94 |
| FLARE | 100.51 | 235.52 | 48.29 | 141.05 |
| FLARE++ | 100.62 | 270.65 | 48.16 | 154.50 |
| Direct | 105.07 | 201.46 | 55.83 | 167.69 |
| Loss only | 94.66 | 187.95 | 51.59 | 188.98 |
| Split | 96.20 | 215.43 | 46.91 | 160.78 |

In the ablation (Table 5), experts alone gave the smallest valve spatial RMSE and slices alone led on the first batch. Removing both changed the valve error by 0.05 kPa. We retained the full network as the reference.

**Table 5 Independent refits of Split. Columns give local interior pressure RMSE (kPa) and speed RMSE (m/s) for each group.**

| Modules | A local | A speed | V local | V speed |
|---|---|---|---|---|
| Neither | 96.43 | 7.194 | 46.96 | 2.684 |
| Slices | 93.27 | 7.267 | 50.22 | 2.754 |
| Experts | 97.67 | 7.139 | 46.37 | 2.670 |
| Both | 96.20 | 7.136 | 46.91 | 2.674 |

### 4.3 Spatial pressure errors and fluid scaling

Figure 5 shows a pressure drop and a narrow high-speed region near the first valve outlet. Split spreads the pressure change over a wider region and predicts a peak speed of 7.02 m/s against 18.62 m/s in CFD.

The spatial RMSE for this case was 45.96 kPa for Split and 55.36 kPa for Loss only. The reference amplitude was 56.00 kPa. From Direct to Split, predicted amplitude increased from 14.29 to 26.56 kPa while correlation changed from 0.590 to 0.581. By Eq. (10), this increase in amplitude reduced RMSE from 48.95 to 45.96 kPa. At the CFD minimum, the predicted deficit was 3.18 kPa against a reference of 170.43 kPa (Fig. 6).

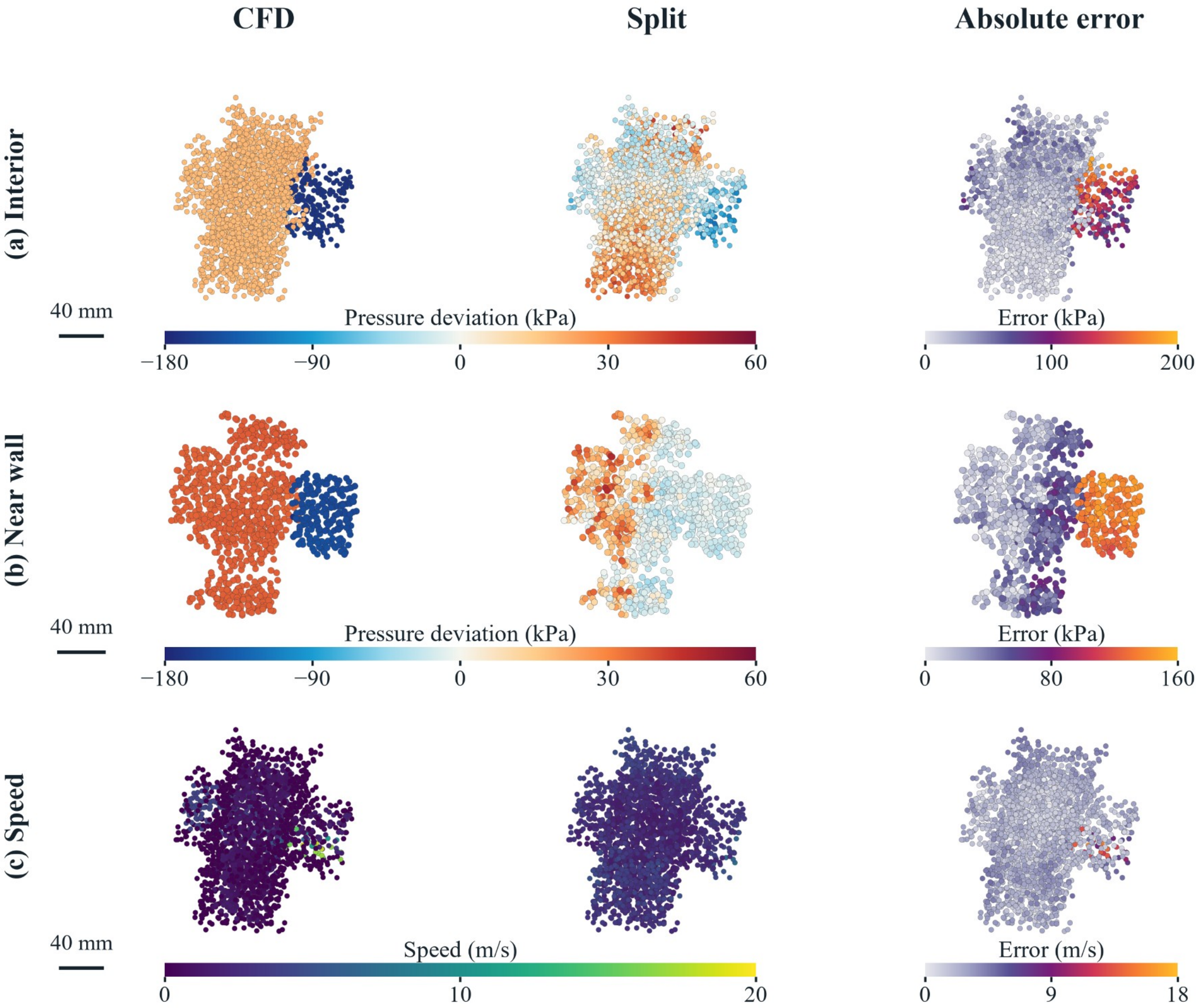

**Fig. 5 First valve, water, seed 42. The inlet is on the left. The first two rows show deviations from each field’s own mean. The third shows speed. CFD and Split share a scale in each row, with a change of slope at zero for pressure.**

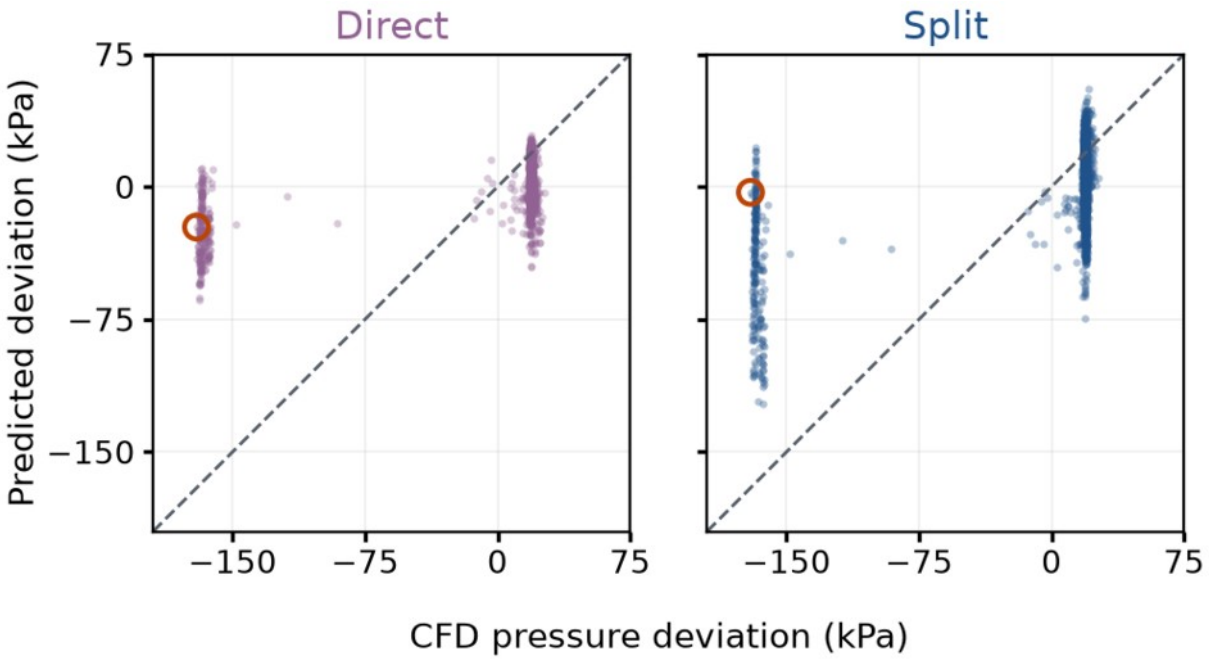

**Fig. 6 Interior deviations at 2,048 locations in the same valve. Circles mark the CFD minimum. Dashed lines indicate equality.**

We also score deviations at the 103 lowest reference pressures per case. We center on all 2,048 locations before selecting the tail and break ties by file order. Figure 7 shows a valve RMSE of 134.42 kPa for Split, 140.20 kPa for Loss only and 145.26 kPa for Direct. At the single minimum the MLP achieved a smaller absolute error than Split, 56.82 against 59.03 kPa.

Figure 8 separates the four valve studies. V1 and V2 used water, V3 and V4 methane. In V2, Split reduced the raw spatial error from 83.97 kPa for FLARE++ to 79.66 kPa. In V3 and V4, FLARE kept this error near 1.5 kPa, compared with about 14 kPa for Split. Split improved on a uniform field in six valves and nine first-batch cases (Fig. 9). Those six valves accounted for 99.38% of the sum of squared CFD deviations across valves. We therefore compare both dimensional errors and fluid-scaled errors.

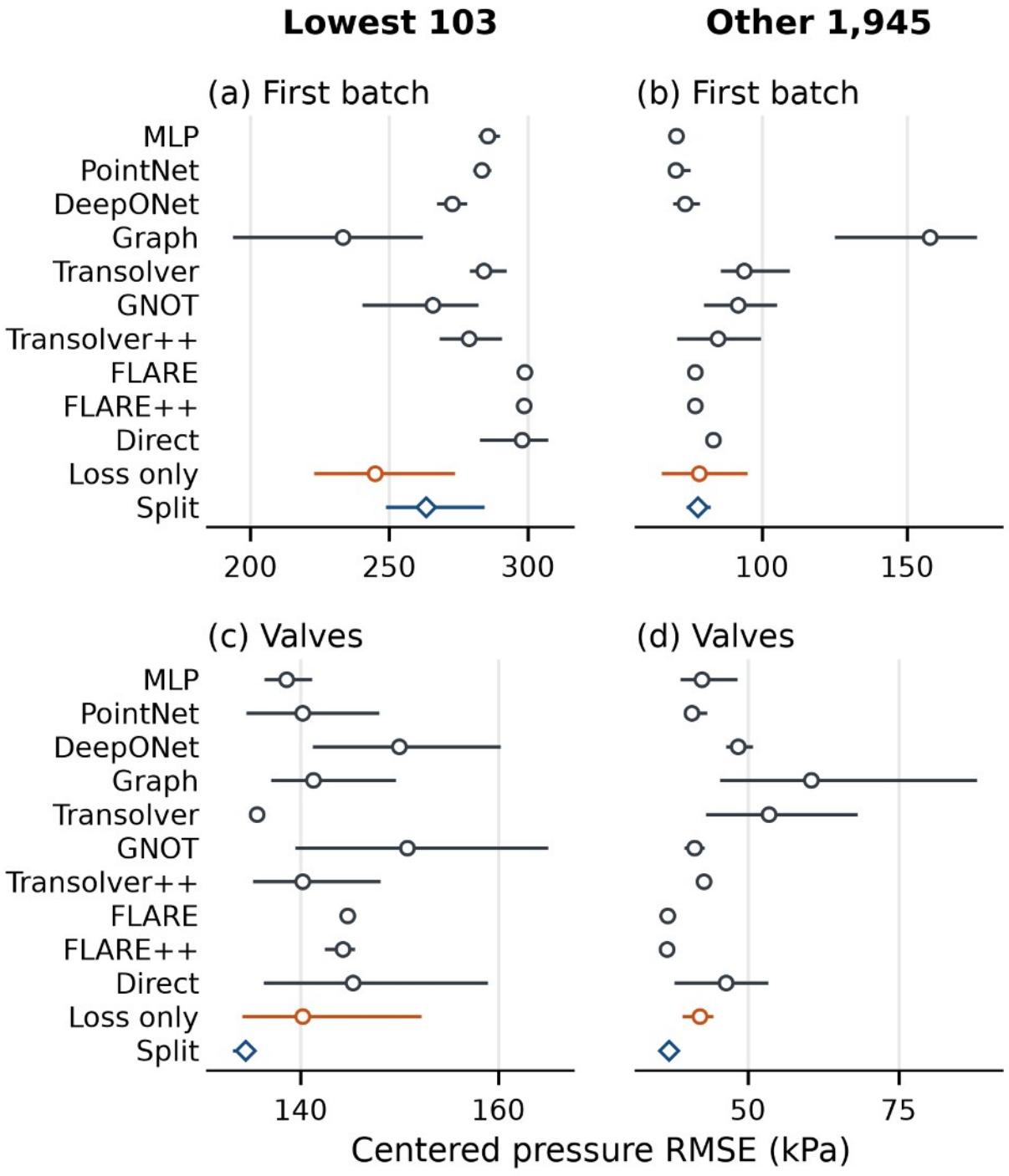

**Fig. 7 Centered RMSE at the 103 lowest CFD pressures and the remaining 1,945 points per case. Markers show means and bars span the three seeds. Scales differ by panel.**

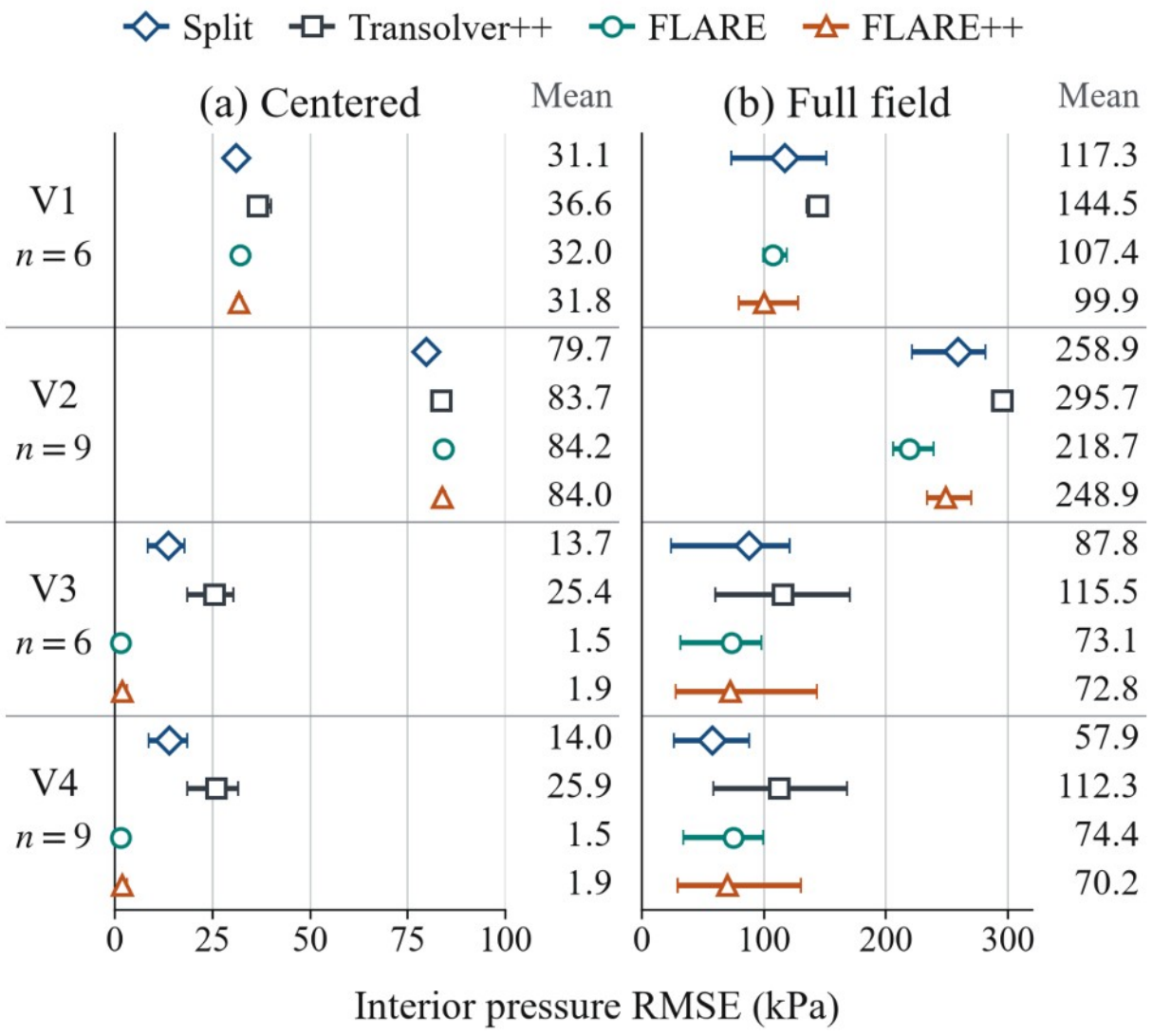

**Fig. 8 Raw interior RMSE by valve study. Markers and numbers give means across three seeds. Bars span their range.**

We matched 15 water and methane pairs by study setting and experiment index. Members have the same computational bounds, recorded cell count and inlet setting. Fourteen of 42 condition entries differ. We compare case amplitudes without pointwise registration. The median water-to-methane ratio of reference pressure amplitude was 1,514, close to the median density ratio of 1,496.

For a descriptive check, we divided each reference amplitude by half the product of its mean simulated density and squared prescribed inlet speed. Figure 10 shows that the ratio of these scaled amplitudes ranges from 0.959 to 1.077 with median 1.013. This comparison uses reference density to interpret the simulations. Projection at inference uses only the fluid code and prescribed speed.

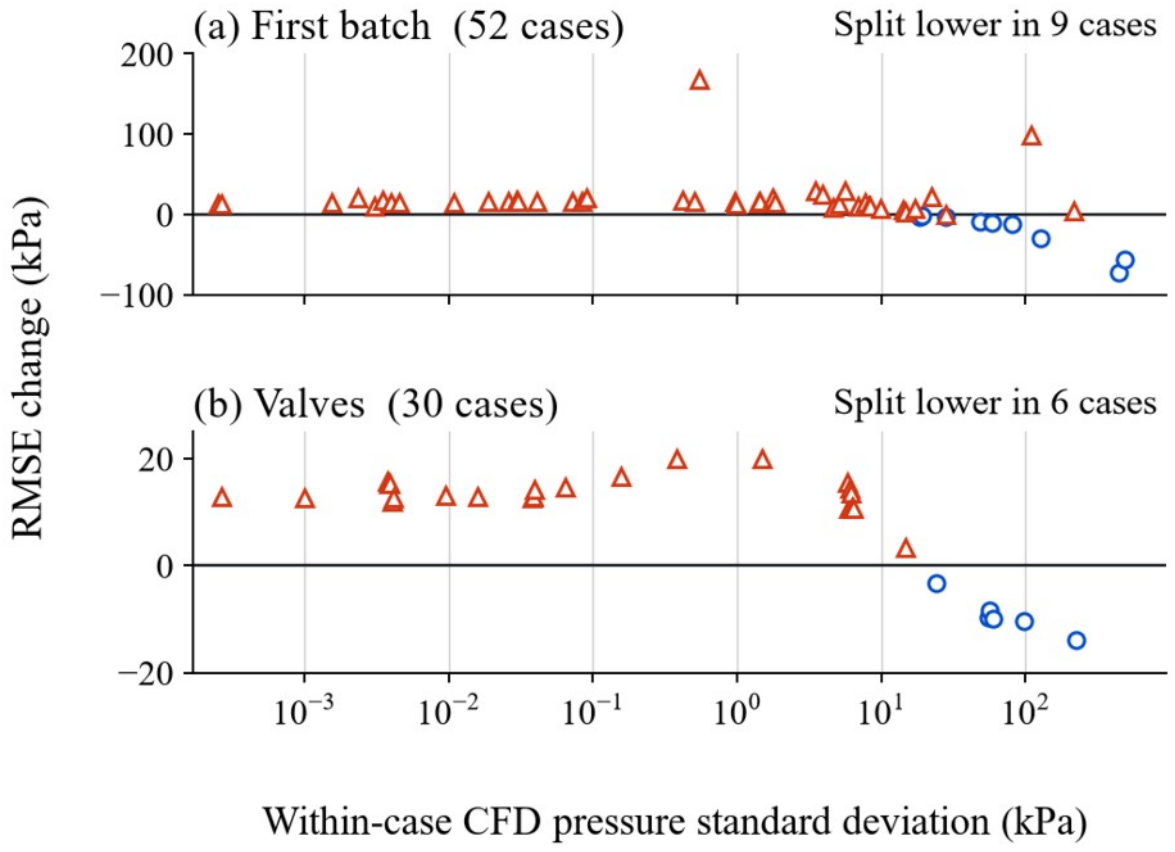

**Fig. 9 Spatial RMSE of Split minus that of a uniform field by case. Circles below zero indicate an improvement. The abscissa is the CFD pressure amplitude.**

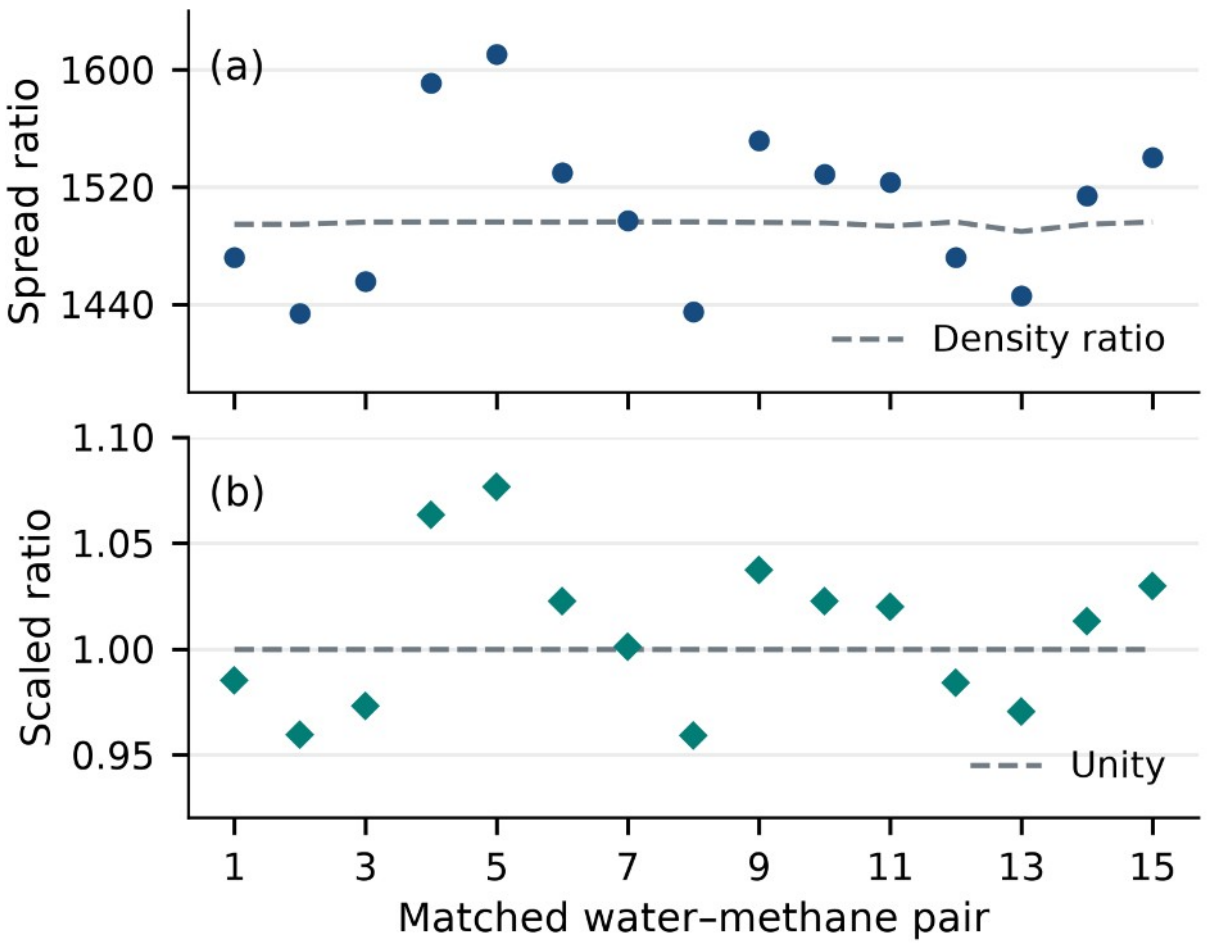

**Fig. 10 Water-to-methane ratio of pressure amplitude before (a) and after (b) dynamic pressure scaling. Dashed lines show density ratio and unity.**

### 4.4 Projection and valve pressure contrasts

We used the recorded ambient pressure of 101.325 kPa as $p_0$. We checked the inlet setting $U$ against the median axial velocity in m/s of the 16 fluid samples nearest the inlet center. The ratio to $U$ ranged from 0.993 to 1.006 over the 240 cases in the four evaluation groups. Inference uses the prescribed setting. With pressure in kPa, the fitted coefficients $(l_f, h_f, c_f)$ were (−0.0001114, 0.09545, 0.009783) for 281 methane cases and (−0.1733, 128.02, 14.104) for 448 water cases.

All 82 reference levels were within the fitted intervals. The amplitude bound covered all 30 valves and 51 of 52 first-batch cases. For case 0594 the reference amplitude was 3.51 kPa against a limit of 0.98 kPa. Its error decreased at all three seeds, although the lower bound on improvement did not apply. For all covered cases we verified Eq. (14) directly.

With the common projection (Fig. 11), Split gave a valve spatial RMSE of 45.79 ± 0.25 kPa against 48.14 ± 0.48 for FLARE++, 48.28 ± 0.18 for FLARE and 48.70 ± 1.14 for Transolver++ (mean ± sample standard deviation over seeds). Split reduced the pooled error relative to FLARE++ by 4.9% and the mean error on 16 of 30 valves. FLARE led on the full field at 128.02 kPa against 141.47 for Split. Its level error was 118.54 kPa against 133.79 for Split.

Water accounted for most of the 2.35 kPa gap. Split gave 64.76 kPa in water against 68.08 kPa for FLARE++. In methane the two errors differed by less than 1 Pa.

Projected Loss only gave 49.65 kPa spatial RMSE. Split improved on it at every seed on 22 valves. Omitting one study at a time left a gain of 3.32 to 4.61 kPa.

In all 45 methane comparisons, Split and Loss only both reached the amplitude bound $R_f$. With amplitude fixed, Eq. (10) attributes the lower error of Split in 44 of these comparisons to improved spatial correlation. Methane RMSE fell from 13.87 to 0.366 kPa after projection of Split, against 0.047 kPa for a uniform field. Water RMSE stayed at 64.76 kPa for Split and 70.21 kPa for Loss only.

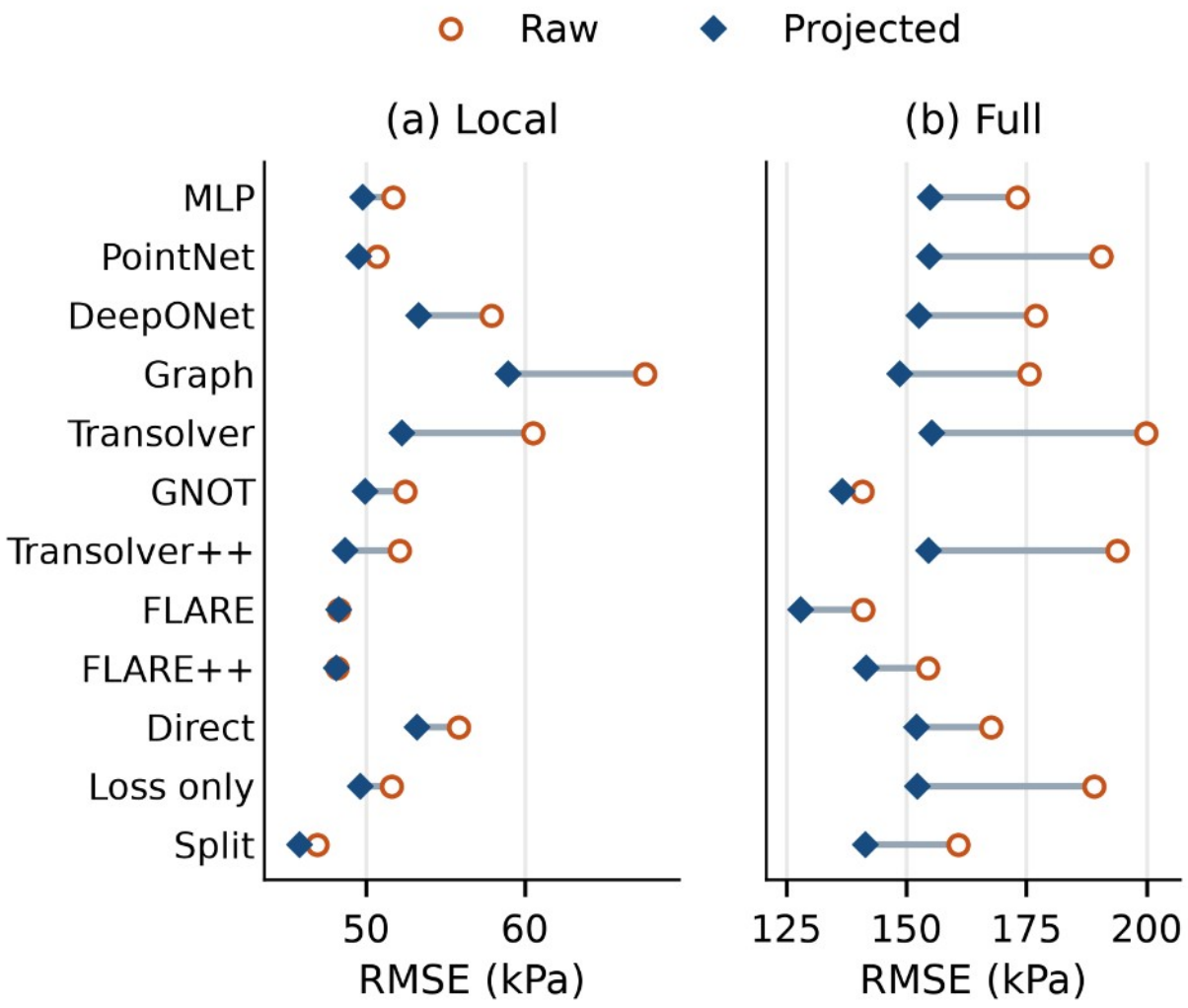

**Fig. 11 Valve errors of 12 matched models under a common training envelope. Each line links the raw and projected three-seed means.**

Across the 15 water and methane pairs, dividing each case error by its reference dynamic pressure before pooling the pair gave a different ranking. Projected Split improved on projected Loss only in all 15 pairs, and projected GNOT improved on projected Split in all 15. In the first batch projected Split gave 92.59 kPa against 100.26 kPa for a uniform field. Removing the five cases with shared conditions and bounding boxes gave 92.02 and 100.72 kPa.

After omitting any one valve or study, projected Split retained a lower pooled spatial error than a uniform field and each recent attention model (Table 6). Its advantage over projected FLARE++ ranged from 0.40 to 2.81 kPa across study deletions. A separate check removed the five valves with a negative solver-wide minimum on the exported pressure scale. These were the five highest-amplitude cases and contributed 98.55% of the total squared deviations. On the other 25, projected Split gave 12.32 kPa against 16.39 kPa for projected Loss only and 6.40 kPa for a uniform field. The gain over a uniform field thus depends on the high-amplitude cases.

**Table 6 Valve spatial RMSE (kPa) after projection. We omit the largest-amplitude case (Peak) or one study. T++ denotes Transolver++.**

| Omit | Uniform | Split | T++ | FLARE | FLARE++ |
| --- | --- | --- | --- | --- | --- |
| None | 48.58 | 45.79 | 48.70 | 48.28 | 48.14 |
| Peak | 26.43 | 25.17 | 28.42 | 26.14 | 25.99 |
| V1 | 51.83 | 48.78 | 51.27 | 51.54 | 51.42 |
| V2 | 17.34 | 16.60 | 19.55 | 17.13 | 17.01 |
| V3 | 54.31 | 51.20 | 54.45 | 53.97 | 53.82 |
| V4 | 58.06 | 54.73 | 58.21 | 57.70 | 57.54 |

Restricting only the amplitude yielded 160.45 kPa full valve RMSE, so most of the full-field gain came from clipping the level. Using the training 95th percentile as the radius gave 45.54 kPa spatial RMSE on valves. It retained all 30 valves within the bound but reduced first-batch coverage from 51 to 49 cases. We kept the training maximum as the main rule. A separate ensemble of 256 extremely randomized trees (Geurts et al., 2006) with minimum leaf size two predicted the scaled level from the same conditions. Combined with the bounded spatial prediction it gave 146.44 kPa full valve error and 228.85 kPa on the first batch.

We also refitted Split at all three seeds using pressure relative to ambient divided by the product of squared inlet speed and a fixed training density for each fluid. The medians of the training case densities were 0.6669 and 997.56 $kg/m^3$. Selection used the original objective after inverse scaling. This variant reduced full valve RMSE to 136.21 kPa and beat uniform spatial pressure in 20 of 30 valves. Its local RMSE was 47.28 kPa. First-batch full error rose to 1,030.01 kPa, with case 0006 contributing 88.1% of its squared error.

A pressure difference between two specified regions is closer to a fitting-level quantity than the average of all pairs. We formed a normalized axial position $\eta = (y - y_{min})/(y_{max} - y_{min})$ using the common computational limits of −113.161 and 48.161 mm. For fractional width $w$ define the end-band contrast as

$$D_w = \overline{p}_{\eta \leq w} - \overline{p}_{\eta \geq 1-w}. \tag{18}$$

At $w = 0.10$ the bands contain 43 to 78 and 49 to 75 points per valve. Mean axial velocity is positive in both. The contrast measures a difference of unweighted static pressure averages at sampled locations. The factor $K$ in Eq. (16) ranges from 7.52 to 8.88 for these counts.

Figure 12 shows why the fluids require separate scales. At 10% width, unprojected Split gave the lowest contrast RMSE across the 12 models at 147.23 ± 0.68 kPa. PointNet followed at 157.41 ± 7.38 kPa. A uniform field gave 161.02 kPa, Loss only 163.75 kPa and GNOT 171.25 kPa. Removing the valve with the largest reference contrast yielded 73.16 kPa for Split against 87.02 kPa for a uniform field.

Among the recent attention models, FLARE++ gave 158.46 ± 2.71 kPa, FLARE 158.62 ± 1.10 kPa and Transolver++ 165.42 ± 18.02 kPa. Thus the advantage of FLARE in full pressure did not extend to a difference that cancels the pressure level. At 5% and 15% widths, raw Split gave 147.48 and 146.72 kPa against 158.13 and 158.39 kPa for FLARE++.

Projection reduced methane contrast RMSE from 5,550 to 175 Pa, compared with 155 Pa for a uniform field. Water RMSE was 208.11 kPa against 227.72 kPa for a uniform field. All reference contrasts were positive. Split recovered the sign in 45 of 45 water predictions and 17 of 45 methane predictions. A positive projection multiplier preserved each sign.

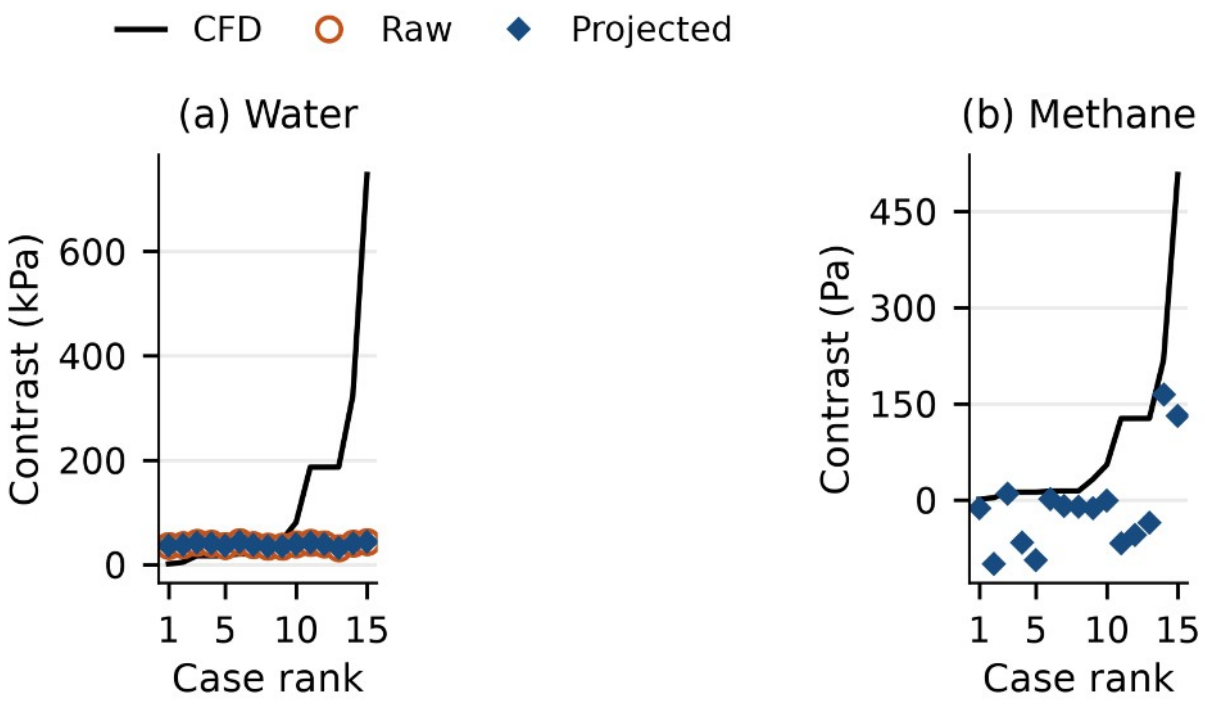

**Fig. 12 End-band contrast at 10% width, ordered by CFD contrast within fluid. Markers average three seeds. Raw and projected water values coincide. The methane panel shows the projected estimates in Pa.**

The end-band contrast and the all-pairs loss answer different questions. For the same subset of 25 valves, the 10% contrast RMSE was 17.24 kPa for projected Split and 20.78 kPa for a uniform field. The corresponding results were 16.71 versus 20.72 kPa at 5% width and 16.86 versus 20.78 kPa at 15% width.

### 4.5 Transfer to withheld fitting families

We withheld 93 mitered bends and 65 straight pipes with conical outlets together from the original training pool. We refitted Split, Loss only, GNOT and the scaled-target Split on the remaining 571 cases with the same 58 validation cases and three seeds. Neither family occurs in validation. The original 82 evaluation cases remain separate.

For profile transfer we used 32 bins of 64 queries and the first and last 256 points as end patches. We excluded 26 training cases whose port centers coincided within $10^{-7}$ m. All 158 evaluation cases had distinct ports. We chose 23 neighbors, the nearest odd integer to the square root of the 545 eligible training cases. The fluid densities came from all 571 training cases. Neither the family name nor the reference pressure enters the matching rule. We developed this rule after examining the neural results and fixed the predicted fields before scoring the profile variants.

All 158 amplitudes met the projection bound. For 12 conical outlets the reference mean fell below the fitted interval by up to 1.15 kPa. For these cases the projection bound applies to the spatial component alone. Table 7 uses the training mean of 248.71 kPa for the uniform field. The tree control uses the same scaled targets as the profiles. We fitted 64 extremely randomized trees separately for the level and for deviations, using operating conditions and port geometry for both. The spatial trees also used normalized Cartesian coordinates at 192 training points per case. We centered their estimates over all interior queries at inference.

**Table 7 Interior pressure RMSE (kPa) on withheld bends (B) and conical outlets (C). Neural rows include projection. Wins count cases with lower spatial RMSE than a uniform field.**

| Set | Method | Level | Local | Full | Wins |
| --- | --- | --- | --- | --- | --- |
| B | Uniform | 139.62 | 13.48 | 140.27 | – |
| | Split | 22.33 | 20.87 | 30.96 | 0 |
| | Loss only | 41.73 | 18.91 | 46.66 | 0 |
| | GNOT | 48.31 | 62.28 | 85.11 | 0 |
| | Scaled Split | 30.56 | 16.87 | 35.41 | 0 |
| | Trees | 23.57 | 11.56 | 26.26 | 60 |
| | Profile | 10.82 | 11.57 | 15.84 | 60 |
| C | Uniform | 810.20 | 68.54 | 813.09 | – |
| | Split | 856.15 | 76.85 | 859.61 | 5 |
| | Loss only | 992.20 | 97.34 | 997.28 | 4 |
| | GNOT | 773.50 | 76.90 | 777.36 | 5 |
| | Scaled Split | 1250.73 | 107.27 | 1255.48 | 10 |
| | Trees | 796.80 | 170.96 | 814.96 | 10 |
| | Profile | 702.83 | 58.84 | 705.29 | 44 |

Aligned profiles reduced spatial RMSE by 14.2% on bends and 14.1% on conical outlets relative to the uniform field. The reduction persisted in each family after removing the case with the largest squared error gain. On bends the Cartesian trees and profiles differed by 0.01 kPa in spatial RMSE. On conical outlets the profile reduced this error from 170.96 to 58.84 kPa. The level accounted for 99.3% of the remaining mean squared field error on conical outlets.

As a diagnostic, we used the CFD field to choose the best nonnegative amplitude for each Split prediction by Eq. (10). Even this reference-assisted rescaling gave 12.88 and 63.37 kPa. The transferred profiles achieved 11.57 and 58.84 kPa by changing the spatial pattern. The within-bin terms in Eq. (17) gave lower bounds of 8.75 and 27.99 kPa.

Reversing the bin order raised spatial errors to 23.95 and 83.04 kPa. Using all 545 donors in the original order gave 11.10 and 68.28 kPa. Bends thus benefited primarily from alignment, while conical outlets also benefited from matching the geometry.

Figure 13 separates the conical outlets by end spread. We fitted a straight line to the transferred deviations by least squares in bin rank to test whether profile curvature matters. For the 27 cases with $A_{out} \leq A_{in}$, spatial RMSE was 106.16 kPa for a uniform field, 104.22 kPa for a linear profile and 89.46 kPa for the transferred curve. The curve captured the steep fall near the outlet. The curve improved on a uniform field in 23 of the other 38 cases. Pooled errors were 15.37, 14.72 and 5.25 kPa for the curve, line and uniform field, respectively. The sign of the first-to-last bin contrast agreed with CFD in all 93 bends and 47 of 65 conical outlets.

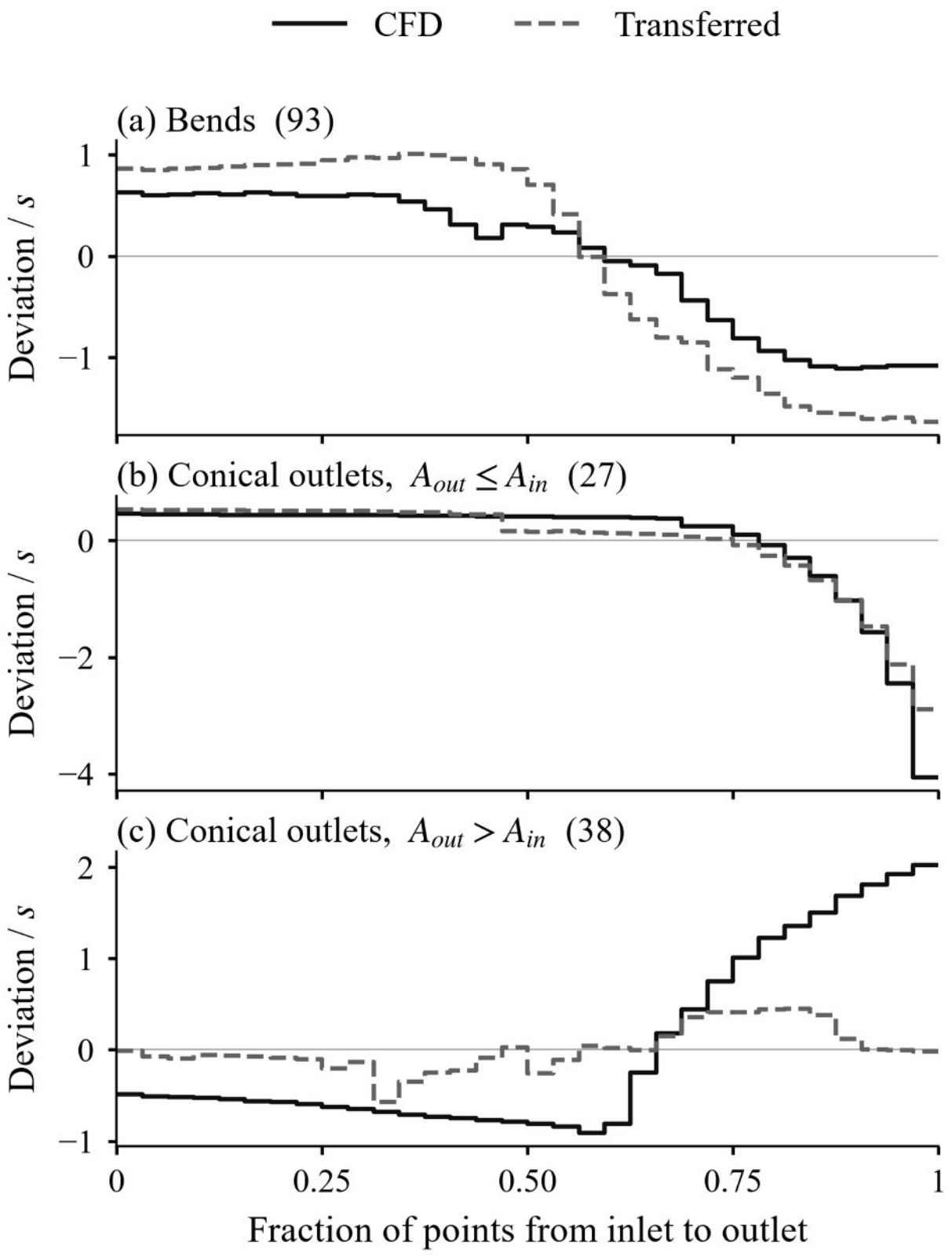

**Fig. 13 Median pressure deviations in chord order. For display, both curves use the CFD amplitude of each case as their scale. Parentheses give case counts.**

To test the effect of resolution, we crossed 16, 32 and 64 bins with 11, 23 and 47 neighbors. Spatial RMSE ranged from 11.47 to 11.62 kPa for bends and from 53.72 to 61.59 kPa for conical outlets. Withholding each of the 17 training families in turn and minimizing the geometric mean of family error ratios to a uniform field selected 11 neighbors and 16 bins. This training-only choice gave 11.48 and 57.90 kPa. The original rule improved nine of 17 training families and 358 of 545 cases. Across the 17 folds the geometric mean error ratio to a uniform field was 1.71 for the original rule and 1.67 for the selected rule.

All 2,139 matches for the mitered bends came from three families of guide-vane bends. Removing any one family retained the spatial gain. Removing all three raised RMSE to 18.46 kPa. The conical outlets drew matches from 11 families. In the largest-amplitude block of two related studies, the error for 15 outlets fell from 142.46 to 120.17 kPa. On the remaining 50 outlets it was 12.99 kPa against 4.25 kPa for a uniform field.

Figure 14 maps the transferred pressures onto three water-filled fittings selected by the end spread ratio alone. In the bend the largest discrepancies cluster near the turn. The transferred curve follows the steep outlet depression in the second case and smooths the pressure recovery in the third. The respective spatial errors were 5.97, 3.15 and 4.56 kPa.

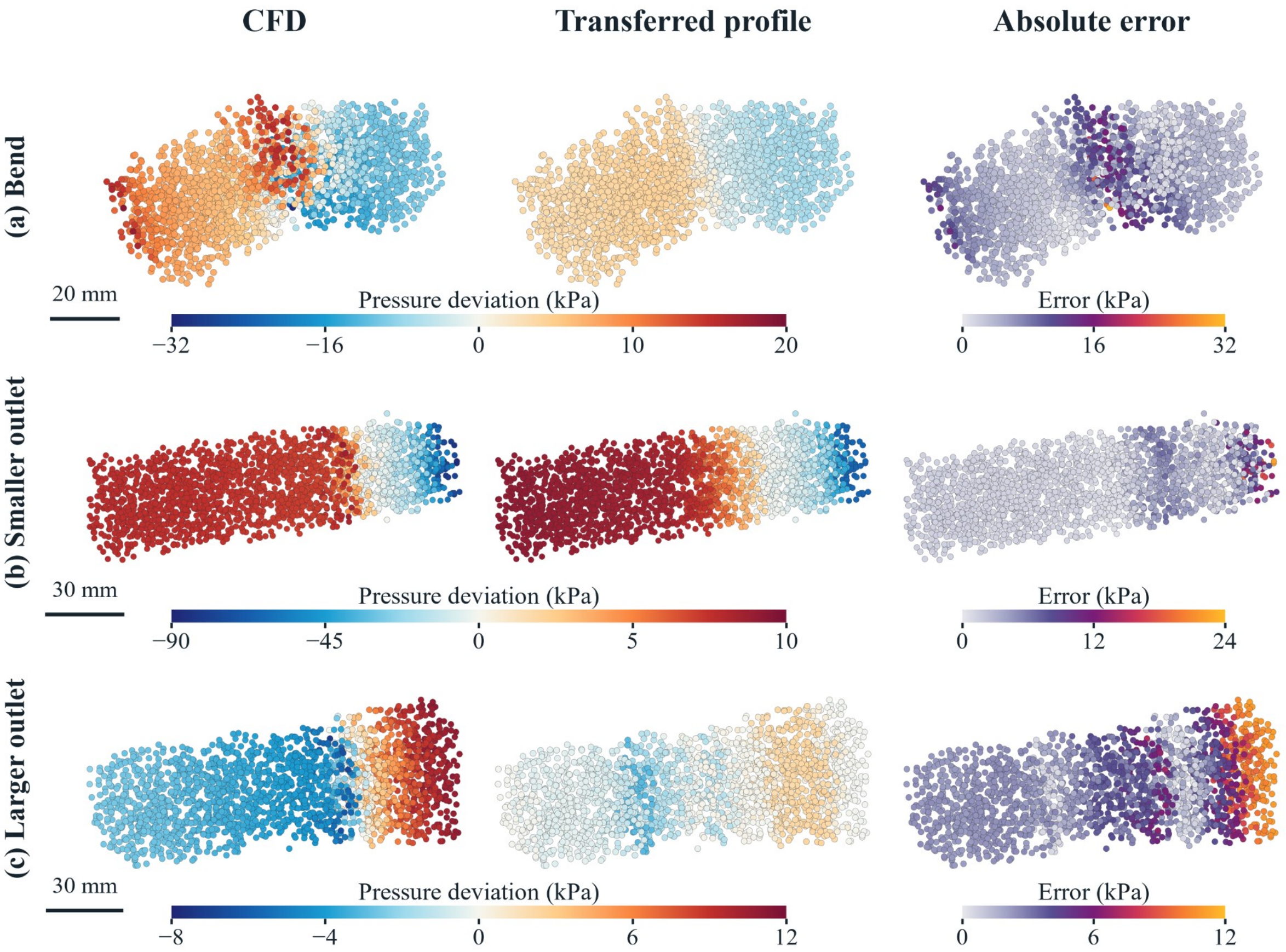

**Fig. 14 Interior pressure deviations and absolute errors on 2,048 samples per fitting. Flow goes from left to right. Each panel row uses the case at the lower median outlet-to-inlet spread ratio in its water group. The pressure scale changes slope at zero. No spatial interpolation is used.**

We also exchanged the mean and deviation estimates at fixed queries (Table 8). The profile estimator used the same 23-neighbor rule on the original partition, with 703 eligible donors from its 729 training cases. The first-batch comparison uses the 49 cases with distinct port centers. On valves, the neural estimator gave lower pooled error for both components. On bends, replacing the neural deviation alone reduced full RMSE from 30.96 to 25.15 kPa. On conical outlets, replacing only the deviation gave 858.19 kPa, while replacing only the mean gave 707.03 kPa. The absolute pressure improvement there came mainly from the mean.

**Table 8 Full interior RMSE (kPa) after exchanging components. The first letter identifies the mean estimator and the second the spatial estimator. S denotes projected Split and P the aligned profile.**

| Group | n | SS | SP | PS | PP |
| --- | --- | --- | --- | --- | --- |
| First | 49 | 207.55 | 237.12 | 838.60 | 846.36 |
| Valves | 30 | 141.47 | 143.37 | 343.72 | 344.51 |
| Bends | 93 | 30.96 | 25.15 | 23.69 | 15.84 |
| Outlets | 65 | 859.61 | 858.19 | 707.03 | 705.29 |

## 5. Conclusion

Separating the pressure level from the spatial field makes the predicted mean invariant to query resampling in the neural decoder. With the same loss and projection, spatial RMSE on 30 withheld valves fell from 49.65 to 45.79 kPa. FLARE++ gave the next lowest spatial error at 48.14 kPa, while FLARE led on the full field at 128.02 kPa. In methane, fixing the amplitudes of Split and Loss only at the same bound isolated the change in spatial pattern. The split decoder increased correlation with CFD in 44 of 45 predictions.

Matching profiles in inlet-to-outlet order extends this decomposition to related fittings. The aligned profiles reduced spatial RMSE relative to a uniform field in 60 of 93 mitered bends and 44 of 65 conical outlets. The bend results depended on access to related bend geometries. For conical outlets with smaller downstream spread, the transferred shape captured a concentrated pressure drop that a straight line smoothed out. Comparing the two components separately distinguishes recovery of this local feature from improved prediction of operating pressure.

## Acknowledgements

The authors received no corporate funding or research grants for this work.

## Conflict of Interest

The authors declare that they have no financial or nonfinancial conflicts of interest.

## Authors Contribution

Yi Zhang conceived the study, developed the method and software, analyzed the simulation archive, ran the numerical experiments, prepared the figures and wrote the original manuscript. Fuzhao Ou, Dan Xiang, Xiyue Zheng, Mengwen Mao, Zhuoyuan Zhou and Zuzhen Chen checked the reproducibility of the results and reviewed the manuscript.

## DATA AVAILABILITY

The accompanying materials include code, partitions, per-case errors and numerical checks. Release of the original industrial geometry, simulation fields, training tensors and model weights requires permission from the data owner.

## REFERENCES

Alkin, B., Bleeker, M., Kurle, R., Kronlachner, T., Sonnleitner, R., Dorfer, M., & Brandstetter, J. (2025). AB-UPT: Scaling neural CFD surrogates for high-fidelity automotive aerodynamics simulations via anchored-branched universal physics transformers. *Transactions on Machine Learning Research*. https://openreview.net/forum?id=nwQ8nitlTZ

Alkin, B., Fürst, A., Schmid, S., Gruber, L., Holzleitner, M., & Brandstetter, J. (2024). Universal physics transformers: A framework for efficiently scaling neural operators. *Advances in Neural Information Processing Systems*, *37*, 25152–25194. https://doi.org/10.52202/079017-0793

Azizzadenesheli, K., Kovachki, N., Li, Z., Liu-Schiaffini, M., Kossaifi, J., & Anandkumar, A. (2024). Neural operators for accelerating scientific simulations and design. *Nature Reviews Physics*, *6*(5), 320–328. https://doi.org/10.1038/s42254-024-00712-5

Boyd, S., & Vandenberghe, L. (2004). *Convex optimization*. Cambridge University Press. https://doi.org/10.1017/CBO9780511804441

Brunton, S. L., Noack, B. R., & Koumoutsakos, P. (2020). Machine learning for fluid mechanics. *Annual Review of Fluid Mechanics*, *52*(1), 477–508. https://doi.org/10.1146/annurev-fluid-010719-060214

Celik, I. B., Ghia, U., Roache, P. J., Freitas, C. J., Coleman, H., & Raad, P. E. (2008). Procedure for estimation and reporting of uncertainty due to discretization in CFD applications. *Journal of Fluids Engineering*, *130*(7), Article 078001. https://doi.org/10.1115/1.2960953

Chen, Z., Badrinarayanan, V., Lee, C.-Y., & Rabinovich, A. (2018). GradNorm: Gradient normalization for adaptive loss balancing in deep multitask networks. *Proceedings of the 35th International Conference on Machine Learning, Proceedings of Machine Learning Research*, *80*, 794–803. https://proceedings.mlr.press/v80/chen18a.html

Dean, W. R. (1927). Note on the motion of fluid in a curved pipe. *The London, Edinburgh, and Dublin Philosophical Magazine and Journal of Science*, *4*(20), 208–223. https://doi.org/10.1080/14786440708564324

Duraisamy, K., Iaccarino, G., & Xiao, H. (2019). Turbulence modeling in the age of data. *Annual Review of Fluid Mechanics*, *51*(1), 357–377. https://doi.org/10.1146/annurev-fluid-010518-040547

Geurts, P., Ernst, D., & Wehenkel, L. (2006). Extremely randomized trees. *Machine Learning*, *63*(1), 3–42. https://doi.org/10.1007/s10994-006-6226-1

Hao, Z., Wang, Z., Su, H., Ying, C., Dong, Y., Liu, S., Cheng, Z., Song, J., & Zhu, J. (2023). GNOT: A general neural operator transformer for operator learning. *Proceedings of the 40th International Conference on Machine Learning, Proceedings of Machine Learning Research*, *202*, 12556–12569. https://proceedings.mlr.press/v202/hao23c.html

Itō, H. (1959). Friction factors for turbulent flow in curved pipes. *Journal of Basic Engineering*, *81*(2), 123–132. https://doi.org/10.1115/1.4008390

Jaegle, A., Gimeno, F., Brock, A., Vinyals, O., Zisserman, A., & Carreira, J. (2021). Perceiver: General perception with iterative attention. *Proceedings of the 38th International Conference on Machine Learning, Proceedings of Machine Learning Research*, *139*, 4651–4664. https://proceedings.mlr.press/v139/jaegle21a.html

Karniadakis, G. E., Kevrekidis, I. G., Lu, L., Perdikaris, P., Wang, S., & Yang, L. (2021). Physics-informed machine learning. *Nature Reviews Physics*, *3*(6), 422–440. https://doi.org/10.1038/s42254-021-00314-5

Kendall, A., Gal, Y., & Cipolla, R. (2018). Multi-task learning using uncertainty to weigh losses for scene geometry and semantics. *2018 IEEE/CVF Conference on Computer Vision and Pattern Recognition*, 7482–7491. https://doi.org/10.1109/CVPR.2018.00781

Kojima, R., Saito, Y., & Okabayashi, K. (2026). Reconstruction of three-dimensional structures from two-dimensional sectional flow fields of cavitating turbulent flows using machine-learning-based super-resolution. *Journal of Fluids Engineering*, *148*(2), Article 021209. https://doi.org/10.1115/1.4069701

Kovachki, N., Li, Z., Liu, B., Azizzadenesheli, K., Bhattacharya, K., Stuart, A., & Anandkumar, A. (2023). Neural operator: Learning maps between function spaces with applications to PDEs. *Journal of Machine Learning Research*, *24*(89), 1–97. https://jmlr.org/papers/v24/21-1524.html

Li, Z., Huang, D. Z., Liu, B., & Anandkumar, A. (2023). Fourier neural operator with learned deformations for PDEs on general geometries. *Journal of Machine Learning Research*, *24*(388), 1–26. https://jmlr.org/papers/v24/23-0064.html

Li, Z., Kovachki, N., Azizzadenesheli, K., Liu, B., Bhattacharya, K., Stuart, A., & Anandkumar, A. (2021). Fourier neural operator for parametric partial differential equations. *Proceedings of the 9th International Conference on Learning*

*Representations*. https://openreview.net/forum?id=c8P9NQVtmnO

Li, Z., Kovachki, N., Azizzadenesheli, K., Liu, B., Stuart, A., Bhattacharya, K., & Anandkumar, A. (2020). Multipole graph neural operator for parametric partial differential equations. *Advances in Neural Information Processing Systems*, *33*, 6755–6766. https://proceedings.neurips.cc/paper/2020/hash/4b21cf96d4cf612f239a6c322b10c8fe-Abstract.html

Li, Z., Kovachki, N., Choy, C., Li, B., Kossaifi, J., Otta, S., Nabian, M. A., Stadler, M., Hundt, C., Azizzadenesheli, K., & Anandkumar, A. (2023). Geometry-informed neural operator for large-scale 3D PDEs. *Advances in Neural Information Processing Systems*, *36*, 35836–35854. https://doi.org/10.52202/075280-1556

Li, Z., Zheng, H., Kovachki, N., Jin, D., Chen, H., Liu, B., Azizzadenesheli, K., & Anandkumar, A. (2024). Physics-informed neural operator for learning partial differential equations. *ACM/IMS Journal of Data Science*, *1*(3), 1–27. https://doi.org/10.1145/3648506

Liu, X., Wu, S., Li, B., Han, R., & Xu, L. (2025). Comparative prediction of pressure and velocity in 3D flow field based on neural networks. *Flow Measurement and Instrumentation*, *104*, 102890. https://doi.org/10.1016/j.flowmeasinst.2025.102890

Lu, L., Jin, P., Pang, G., Zhang, Z., & Karniadakis, G. E. (2021). Learning nonlinear operators via DeepONet based on the universal approximation theorem of operators. *Nature Machine Intelligence*, *3*(3), 218–229. https://doi.org/10.1038/s42256-021-00302-5

Luo, H., Wu, H., Zhou, H., Xing, L., Di, Y., Wang, J., & Long, M. (2025). Transolver++: An accurate neural solver for PDEs on million-scale geometries. *Proceedings of the 42nd International Conference on Machine Learning, Proceedings of Machine Learning Research*, *267*, 41432–41449. https://proceedings.mlr.press/v267/luo25o.html

Menter, F. R. (1994). Two-equation eddy-viscosity turbulence models for engineering applications. *AIAA Journal*, *32*(8), 1598–1605. https://doi.org/10.2514/3.12149

Moody, L. F. (1944). Friction factors for pipe flow. *Transactions of the ASME*, *66*(8), 671–678. https://doi.org/10.1115/1.4018140

Olapojoye, A. O., Nostratinia, A., & Hassanipour, F. (2026). Physics and geometry-informed neural networks for flow prediction in bifurcated ducts under periodic boundary conditions. *Journal of Fluids Engineering*, *148*(10), Article 101201. https://doi.org/10.1115/1.4072098

Pfaff, T., Fortunato, M., Sanchez-Gonzalez, A., & Battaglia, P. W. (2021). Learning mesh-based simulation with graph networks. *Proceedings of the 9th International Conference on Learning Representations*. https://openreview.net/forum?id=roNqYL0_XP

Puri, V., Bandreddi, S. D. G., Zhang, Y. J., & Kara, L. B. (2026). *FLARE++: Low-rank attention with attention-synthesized routing* [Preprint]. arXiv. https://arxiv.org/abs/2608.11519v2

Puri, V., Joglekar, A., Bandreddi, S. D., Ferguson, K., Chen, Y., Zhang, Y. J., & Kara, L. B. (2026). FLARE: Fast low-rank attention routing engine. *Transactions on Machine Learning Research*. https://openreview.net/forum?id=zjTqjNr76I

Qi, C. R., Su, H., Mo, K., & Guibas, L. J. (2017). PointNet: Deep learning on point sets for 3D classification and segmentation. *2017 IEEE Conference on Computer Vision and Pattern Recognition (CVPR)*, 77–85. https://doi.org/10.1109/CVPR.2017.16

Qi, C. R., Yi, L., Su, H., & Guibas, L. J. (2017). PointNet++: Deep hierarchical feature learning on point sets in a metric space. *Advances in Neural Information Processing Systems*, *30*. https://proceedings.neurips.cc/paper/2017/hash/d8bf84be3800d12f74d8b05e9b89836f-Abstract.html

Raissi, M., Perdikaris, P., & Karniadakis, G. E. (2019). Physics-informed neural networks: A deep learning framework for solving forward and inverse problems involving nonlinear partial differential equations. *Journal of Computational Physics*, *378*, 686–707. https://doi.org/10.1016/j.jcp.2018.10.045

Roache, P. J. (1994). Perspective: A method for uniform reporting of grid refinement studies. *Journal of Fluids Engineering*, *116*(3), 405–413. https://doi.org/10.1115/1.2910291

Sousa, P., Afonso, A., & Veiga Rodrigues, C. (2024). Application of machine learning to model the pressure Poisson equation for fluid flow on generic geometries. *Neural Computing and Applications*, *36*(26), 16581–16606. https://doi.org/10.1007/s00521-024-09935-0

Stern, F., Wilson, R. V., Coleman, H. W., & Paterson, E. G. (2001). Comprehensive approach to verification and validation of CFD simulations—Part 1: Methodology and procedures. *Journal of Fluids Engineering*, *123*(4), 793–802. https://doi.org/10.1115/1.1412235

Tsgoev, C., Sakharov, D., Bratenkov, M., & Mullyadzhanov, R. (2026). Fast parametric three-dimensional physics-informed neural network approach for fluid flows in complex geometries. *Results in Engineering*, *30*, 110582. https://doi.org/10.1016/j.rineng.2026.110582

Vaswani, A., Shazeer, N., Parmar, N., Uszkoreit, J., Jones, L., Gomez, A. N., Kaiser, Ł., & Polosukhin, I. (2017). Attention is all you need. *Advances in Neural*

*Information Processing Systems*, *30*. https://proceedings.neurips.cc/paper/2017/hash/3f5ee243547dee91fbd053c1c4a845aa-Abstract.html

Wu, H., Luo, H., Wang, H., Wang, J., & Long, M. (2024). Transolver: A fast transformer solver for PDEs on general geometries. *Proceedings of the 41st International Conference on Machine Learning, Proceedings of Machine Learning Research*, *235*, 53681–53705. https://proceedings.mlr.press/v235/wu24r.html

Zaheer, M., Kottur, S., Ravanbakhsh, S., Póczos, B., Salakhutdinov, R., & Smola, A. J. (2017). Deep sets. *Advances in Neural Information Processing Systems*, *30*. https://proceedings.neurips.cc/paper/2017/hash/f22e4747da1aa27e363d86d40ff442fe-Abstract.html

Zhao, H., Jiang, L., Jia, J., Torr, P. H. S., & Koltun, V. (2021). Point transformer. *2021 IEEE/CVF International Conference on Computer Vision (ICCV)*, 16239–16248. https://doi.org/10.1109/ICCV48922.2021.01595

Zhong, W., Bi, J., Oancea, V., & Meidani, H. (2026). PGD-NO: A neural operator with precomputed geometry decomposition for 3D million-scale physics simulations. *Proceedings of the 43rd International Conference on Machine Learning, Proceedings of Machine Learning Research*, *306*, 164215–164234. https://proceedings.mlr.press/v306/zhong26a.html

Zhou, H., Wu, H., Shangguan, H., Ma, Y., Weng, H., Wang, J., & Long, M. (2026). Transolver-3: Scaling up transformer solvers to industrial-scale geometries. *Proceedings of the 43rd International Conference on Machine Learning, Proceedings of Machine Learning Research*, *306*, 166009–166030. https://proceedings.mlr.press/v306/zhou26ay.html

## NOMENCLATURE

| | | | | |
|---|---|---|---|---|
| $a$ | Pressure level output | | $n, N$ | Query and full sample sizes |
| $A, B'$ | Disjoint query regions | | $n_A, n_B$ | Sample counts in A and B′ |
| $A_{\mathrm{in}}, A_{\mathrm{out}}$ | Inlet and outlet patch spreads | | $\mathbf{n}_{s,i}$ | Outward unit normal |
| $b_i$ | Point output before centering | | $p_i, p_0$ | Static and reference pressures |
| $B$ | Expected query mean error | | $\hat{p}_i, p^*$ | Predicted and projected pressures |
| $c$ | Condition embedding | | $Q$ | Current query set |
| $c_f$ | Amplitude coefficient for fluid f | | $r_i$ | Centered pressure |
| $d_i$ | Wall distance | | $R_f$ | Amplitude limit for fluid f |
| $D$ | Regional pressure difference | | $s$ | RMS amplitude of centered pressure |
| $D_w$ | End-band pressure difference | | $u_i$ | Additive local prediction |
| $\mathbf{e}$ | Unit vector from inlet to outlet | | $U$ | Prescribed inlet speed |
| $e_i$ | Pointwise pressure error | | $V$ | Variance of query mean error |
| $E$ | Centered pressure RMSE | | $w$ | Relative end-band width |
| $f$ | Fluid index | | $W$ | Mean squared variation within bins |
| $g$ | Additive global prediction | | $\mathbf{x}_i$ | Sample position |
| $\hat{\mathbf{g}}_i$ | Estimated unit wall-distance gradient | | $\mathbf{x}_{s,i}$ | Projected near-wall position |
| $h_f$ | Upper level coefficient | | $y$ | Axial coordinate |
| $I_f$ | Admissible pressure level interval | | $z_i, z_\mu$ | Standardized residuals |
| $J$ | Mean squared sample distance | | $\alpha$ | Radial multiplier |
| $K$ | Contrast amplification factor | | $\delta_Q$ | Query mean error |
| $l_f$ | Lower level coefficient | | $\eta$ | Normalized axial coordinate |
| $L_p$ | Pressure training loss | | $\mu, \mu_0$ | Case mean and training mean |
| $m^*$ | Projected mean pressure | | $\rho$ | Spatial correlation |
| $M$ | Number of equal-count bins | | $\rho_f$ | Median training density for fluid f |
| $M_Q$ | Predicted query mean | | $\sigma_\mu, \sigma_r$ | Level and deviation scales |